\documentclass{article}
\usepackage{graphicx}
\usepackage{amsmath}
\usepackage{amsfonts}
\usepackage{amssymb}
\usepackage{caption}
\usepackage{subcaption}
\usepackage{siunitx}
\usepackage[T1]{fontenc}
\usepackage{booktabs}
\usepackage[normalem]{ulem}
\usepackage[dvipsnames]{xcolor}
\usepackage{cleveref}
\usepackage{tikz}
\usetikzlibrary{arrows.meta, positioning, shapes.geometric, fit}
\usepackage[
  backend=biber,
  style=numeric,
  giveninits=true,
  maxbibnames=999,
  url=false,
  eprint=true,
  isbn=false,
  doi=true,
  sorting=none
]{biblatex}

\renewbibmacro{in:}{}

\DeclareFieldFormat[article,inbook,incollection,inproceedings,patent,thesis,unpublished]{title}{#1\isdot}

\usepackage{algorithm}
\usepackage{algpseudocode}

\usepackage[
left=1in,
right=1in,
bottom=0.75in,
top=1in,
footskip=0.5in,
]{geometry}

\usepackage{algorithm}
\usepackage{algpseudocode}
\title{Online Learning of Deep Probabilistic Collision Models for Direct Molecular Simulation of Rarefied Gas Flows}
\author{Nicholas Daultry Ball\thanks{Mathematical Institute, University of Oxford, Oxford OX2 6GG, UK} $^{,}$\thanks{Corresponding author, nicholas.daultryball@maths.ox.ac.uk}
\and
Jonathan F. MacArt\thanks{Department of Aerospace and Mechanical Engineering, University of Notre Dame, Notre Dame, IN 46556, USA}
\and 
Justin Sirignano\footnotemark[1]
}

\begin{document}
\maketitle
\begin{abstract}
We develop a machine learning method to accelerate Direct Molecular Simulation (DMS) of rarefied gas flows with active rotational degrees of freedom. DMS evaluates molecular collisions through Classical Trajectory Calculations (CTC), integrating the trajectories of interacting molecules under an intermolecular potential. This provides a microscopically motivated alternative to phenomenological collision models, but at substantial computational cost.  We accelerate DMS by replacing trajectory calculations with a neural network model of collision outcomes. Our model learns the conditional distribution of the collision outcomes, given the pre-collision state. Collision outcomes are then sampled directly from the learned distribution. Since generating training data requires expensive trajectory calculations, the model is trained in situ during an initial simulation phase, concentrating the training budget on collision states encountered in the flow rather than requiring a broadly sampled offline dataset. Comparisons with an offline-trained collision model and direct flow-level surrogates using DeepONet and Fourier neural operators show that these approaches can fail to reproduce CTC-DMS at conditions not represented in their training data, whereas the online ML-DMS method gives good agreement across the conditions considered. Our method reproduces CTC-DMS simulations of non-equilibrium flows without requiring calibration of a phenomenological model, and while ensuring exact conservation of momentum and energy. We demonstrate the method on 1D and 2D non-equilibrium rarefied flows in nitrogen, where it closely reproduces CTC-DMS at significantly reduced computational cost ($1.4$--$10\times$), for the 1D shock at Mach numbers 1.71-15, and for the supersonic flow around a flat plate in the transitional regime at Mach 3 and 5.

\end{abstract}

\section{Introduction}

Accurate and computationally efficient simulations of rarefied gas flows are important for engineering applications such as re-entry aerodynamics and micro-channel flows. The most widely used numerical method is Direct Simulation Monte Carlo (DSMC), in which molecular collisions are represented by simplified models, such as the Variable Hard Sphere (VHS) and Larsen–Borgnakke models. Direct Molecular Simulation (DMS) instead evaluates the outcomes of collisions using Classical Trajectory Calculations (CTC), integrating the trajectories of interacting molecules under an intermolecular potential. The collision outcomes are therefore determined directly by the potential, not from prescribed collision and relaxation laws.

The principal limitation of DMS is its computational cost. For example, high-fidelity simulation of the hypersonic flow of air over a blunt wedge required 5 million CPU hours \cite{DMS_blunt_wedge}. A large number of collision events must be resolved, with each requiring the numerical integration of molecular trajectories. However, the particle simulation does not require the complete molecular trajectories, but only the resulting changes in particle velocities and internal energies. This suggests that the computational cost could be substantially reduced by learning the distribution of outcomes of molecular collisions, rather than repeatedly resolving the underlying microscopic dynamics.

We develop a machine learning method to accelerate DMS by replacing trajectory calculations with a neural network model of collision outcomes. We previously demonstrated this approach for monatomic gases \cite{DAULTRYBALL2026114601}, where the scattering angle can be learned as a deterministic function of the collision energy and impact parameter. In this paper we extend the method to nitrogen with active rotational degrees of freedom, as a further step towards the simulation of non-equilibrium flows in reacting air. The diatomic problem is more challenging because collision outcomes also depend on the rotational energies and molecular orientations.

Collisions between diatomic molecules redistribute energy between translational and internal energy modes, and their outcomes depend strongly on the initial molecular orientations, which are sampled randomly during CTC. Although the deterministic collision outcome can depend sensitively on the initial molecular orientations, the distribution of outcomes obtained by sampling these orientations is considerably smoother (\Cref{fig:ic_sensitivity}). Rather than attempting to learn the high-dimensional deterministic map including these orientations, we therefore model the conditional distribution of collision outcomes given the reduced pre-collision state. A Mixture Density Network (MDN) \cite{bishop} is used to represent the joint distribution of scattering angle and rotational-energy redistribution, from which collision outcomes can be sampled directly. The parametrisation of these outcomes ensures exact conservation of momentum and energy (\Cref{sec:MDN}). Learning the distribution of collision outcomes conditional on the pre-collision state is a new approach compared to our previous work on the monatomic case.

The MDN model is trained in situ using CTC collision data generated during an initial phase of the simulation, after which it is held fixed and used to evaluate subsequent collisions. Since each training sample requires an expensive trajectory calculation, the choice of training data is important to the computational efficiency of the method. By drawing these data from the simulation itself, the training procedure concentrates the available CTC evaluations on collision states encountered in the flow, rather than requiring a pre-generated dataset covering a broad range of possible conditions. The resulting online ML-DMS method is validated over a broad range of non-equilibrium simulations using a single set of hyperparameters. We also compare against a model trained offline on a dataset of three million collisions sampled over a broad range of collision conditions. While this model reproduces CTC-DMS results at some flow conditions, it fails to reproduce the shock structure at others, illustrating the difficulty of constructing a single offline collision dataset suitable for a wide range of conditions (\Cref{sec:offline}).

The DMS method was introduced by Koura in a series of papers \cite{Koura_argon,Koura_N2_eq, Koura_1997} in which the method is referred to as CTC-DSMC, and more recently implemented efficiently on GPUs \cite{NORMAN2013153} and applied to the 2D flow around a cylinder \cite{DMS_cylinder,DMS_cylinder_two} and the reacting flow around a double cone \cite{DMS_double_cone}. A detailed review of the DMS method can be found in \cite{MD_review}.

Machine learning methods are now widespread in modelling continuum flows \cite{turbulence_data}. Key applications include directly learning the solution of the governing partial differential equations (PDEs) \cite{PINN, DGM} and learning physics-based closures and wall models \cite{LES_closure_opt,nair,sanderse_turbulence}. Although applications of machine learning to rarefied gas flows are not as fully developed as in the continuum case, it is an area of increasing interest in the community. As in the continuum case, a variety of Physics Informed Neural Network (PINN) approaches to solution of the Boltzmann equation have been proposed, for example \cite{MILLER2022111541,relaxnet}. \cite{ROOHI2026110785} attempts to directly produce shock profiles as the outputs of a neural network model. \cite{ilin2026a,score_landau} applied machine learning to exploit the structure of the Landau equation of plasma physics via a score-matching method which requires only very light training. \cite{torrilhon} uses ML based closure models in the regularised Grad 13-moment equations to closely reproduce DSMC simulations of 1D shocks and 2-shock interactions in argon at significantly reduced computational cost.

Other previous work has used ML to model monatomic collision dynamics. \cite{roohi_cryogenic,roohi_vhs_angle} replace CTC calculations in argon, using the Lennard-Jones and J\"ager potentials, with evaluation of a neural network. The resulting networks are applied to normal shock waves as well as the flow around a 2D cylinder, with a computational speedup of around $20$--$40\%$ compared to direct evaluation of the CTC.

The most similar prior work to that presented in this paper is \cite{vollebregt}, which also trains and evaluates mixture density models for the post-collision distribution of energy for inelastic collisions, in their case for hydrogen molecules, and incorporates the resulting models into DSMC simulations. However, the use of these models relied on an a priori estimate of the proportion of inelastic collisions, and the models were only used to evaluate those collisions selected to be inelastic. They also model only the energy transfer and not the collision angle, and the models are only evaluated on 0D simulations. 

\cite{arnold_state_to_distribution} takes a related approach for reactive atom–diatom collisions, using a neural network to predict the distributions of post-collision internal energy, vibrational and rotational quantum numbers from quasi-classical trajectory data. Their model is trained offline and predicts the three marginal distributions as values on discrete grids, rather than the joint distribution of collision outcomes. Although they demonstrate accurate predictions of product-state distributions and reaction rates, the model is not evaluated within DSMC simulations. 

A related approach is to train ML models of gas surface interaction using MD scattering data \cite{schütte2026conditionalnormalizingflowgassurface}. Gas-surface interactions are a significant source of uncertainty when applying DSMC and DMS results to realistic geometries, and the use of MD would be prohibitively expensive. Such models could complement ML-DMS by providing improved gas-surface boundary conditions. This work also uses an additional term in the loss function to encourage the model to approximately satisfy the detailed balance property. In our method we did not find that including this loss term improved the accuracy of the results. However a method which is constrained to satisfy detailed balance remains highly desirable both on physical grounds and in order to reduce the required training data \cite{DSMC_Stat_Mech}.

Other previous attempts at data driven collision models for rarefied, neutral gases with active rotational degrees of freedom have mostly focussed on calibrating the parameters of existing DSMC models such as the Larsen-Borgnakke energy exchange model. For example \cite{kosyanchuk} performs a detailed study of a dataset of collisions in nitrogen, with a focus on calibrating models for the inelastic collision probability.

Our contribution is to develop a deep probabilistic model for the joint distribution of scattering and rotational-energy redistribution in diatomic collisions, conditional on the reduced pre-collision state. This allows us to model collision outcomes which depend sensitively on unresolved molecular orientations, without attempting to learn the full high-dimensional deterministic collision dynamics. We train the model online using CTC data generated during the simulation, concentrating the training data on the collision states relevant to the flow under consideration, rather than requiring a broadly sampled offline dataset. By sampling from the learned distribution, we replace costly CTC evaluations while conserving momentum and energy exactly.

We demonstrate that the resulting ML-DMS method closely reproduces CTC-DMS predictions of non-equilibrium flow structure in one-dimensional stationary shocks at freestream Mach numbers $1.71$–$15$, and in two-dimensional supersonic flow over a flat plate, with computational acceleration of approximately $2$–-$10\times$ and $1.4$–-$3.5\times$, respectively. Unlike conventional DSMC using Variable Hard Sphere (VHS) and Larsen–Borgnakke models, our method does not require calibration of a phenomenological collision or relaxation model. We also compare against an offline-trained collision model, which reproduces CTC-DMS at some conditions but fails to reproduce the shock structure at others, illustrating the advantage of concentrating training data on the collision states encountered in the simulation.

An alternative approach to accelerating rarefied-flow simulations is to learn the flow solution directly, for example using neural operator architectures such as DeepONet \cite{deeponet}. Once trained, such models can provide predictions at very low computational cost, but their accuracy at flow conditions not represented in the training data depends on their ability to generalise to unseen conditions. By contrast, our approach retains the particle-based simulation of the flow and uses machine learning only to replace the expensive molecular trajectory calculations. To illustrate this distinction, we also train a DeepONet surrogate on a subset of flow conditions for both the 1D and 2D cases (\Cref{sec:deeponet}), before evaluating on previously unseen conditions. In these experiments, the direct surrogates reproduce the training solutions accurately but exhibit substantial discrepancies at the held-out conditions, whereas ML-DMS closely reproduces CTC-DMS using collision data generated in situ.

In \Cref{sec:dsmc_dms} we give background on the DSMC and DMS methods and explain our numerical setup. \Cref{sec:ML_models} gives details of the model architecture and how it is incorporated into the DMS method, as well as the online training algorithm. \Cref{sec:offline} motivates the online training method by demonstrating that an offline-trained model which provides good results for the conditions at which it was trained can fail to generalise. \Cref{sec:numerical_results,sec:2d} present an in-depth comparison of numerical results for our ML-DMS method against the benchmark CTC-DMS method for the 1D and 2D flow conditions respectively. We compare against traditional scientific machine learning approaches which aim to directly predict the flow field in \Cref{sec:deeponet}. The computational efficiency of the method is discussed in \Cref{sec:comp_cost}.

\section{DSMC and DMS for Rotational Degrees of Freedom}
\label{sec:dsmc_dms}

The DSMC and DMS methods aim to approximate the state of a gas with a relatively small number of simulation particles, each one of which represents $W_p$ physical molecules. The difference between DSMC and DMS is in the details of molecular collisions. DSMC uses collision and internal-energy relaxation models such as VHS and Larsen–Borgnakke, with parameters typically determined from experimental data. By contrast, DMS evaluates collision outcomes by integrating the trajectories of interacting molecules using an intermolecular potential. This allows DMS to capture collision dynamics directly from the molecular interaction model, but requires an expensive trajectory calculation for each collision event. In principle, using an accurate ab initio potential energy surface, DMS is a higher-fidelity alternative to DSMC, but at significantly higher computational cost.

For a diatomic molecule such as nitrogen, each simulation particle has a position $x$, velocity $v$ and rotational energy $E_{rot}$. For the purposes of this paper we neglect any activation of the vibrational modes, even in cases where this is not physically realistic. 

The spatial domain is divided into cells with length $\Delta x$ less than the mean free path of the gas, and nominal volume $V_{cell}$. At each timestep, of length $\Delta t$, the simulation is updated by choosing pairs of particles within each cell to collide, changing their velocities and internal energies. This collision phase is split into $C$ substeps. At the end of the collision step, all particles are convected by their velocities. 

At each collision substep, in each cell, $N_c$ pairs of particles are selected uniformly at random to undergo a virtual collision. The rate of collisions for particles with relative velocity $g$ is determined by the cross section $\sigma(g)$. For a cell with $N$ particles having velocities $\left\{v_i\right\}_{i=1}^N$ calculate an upper bound $\Sigma=\sigma(\Delta v_{max})\Delta v_{max}$, with $\Delta v_{max}=2\max_i\lvert v_i - \frac{1}{N}\sum_{j=1}^Nv_j\rvert$. Then,
\begin{equation}
    N_c=\frac{N(N-1)W_p\Sigma \Delta t}{2 C V_{cell}}.
\end{equation}
$C$ is chosen so that $N_c<N$ at all times during the simulation \cite{pareschi_dsmc}. In our simulations $C=1$ for DSMC and $C>1$ for DMS since the DMS cross section is significantly larger than the DSMC cross section. Values of $C$ for each test case are given in Table~\ref{table:sim_params}. 

Each of the $N_c$ pairs, with indices $(i,i')$, then undergoes a real collision with probability,\begin{equation}
    \frac{\sigma(\lvert v_i-v_{i'}\rvert)\lvert v_i-v_{i'}\rvert}{\Sigma}.
\end{equation}
Those pairs which are accepted for a real collision have their velocities and internal energies updated. Conservation of momentum in the collision means the post-collision velocities are,
\begin{align}
    v'_i&=\frac{v_i + v_{i'}}{2} + \frac{g'}{2},\\
    v'_{i'}&=\frac{v_i + v_{i'}}{2} - \frac{g'}{2}, \label{eqn:cmass_frame}
\end{align}
given a new value of the relative velocity $g'$. The internal energies may also be updated.

After the collision steps, the particle positions are updated as,\begin{equation}
    x_i(t+\Delta t) = x_i(t) + v_i \Delta t.
\end{equation}

DMS and DSMC differ only in how particles are selected to collide at each timestep, and in the rules for updating their post-collision states. 
\subsection{Larsen-Borgnakke Procedure}
 The VHS model is commonly used for collisions in DSMC simulations \cite{bird_book}. A complete description of our implementation for elastic collisions is given in \cite{DAULTRYBALL2026114601}.

An additional step is required to redistribute the internal energy of the colliding particles using the Larsen-Borgnakke procedure. Once a pair of simulation particles has been selected for a collision, and their velocities updated, they are then selected for internal energy exchange with probability $p_{rot}$. Let the molecules have degrees of freedom for each of rotational and translational motion given by $\zeta_{A,rot}$, $\zeta_{A,tr}$. We also assume a constant characteristic timescale for relaxation of the rotational modes to their equilibrium energy, given as a multiple of the collision time $\tau_{coll}$, $\tau_{rot}=Z_{rot}\tau_{coll}$. Each accepted collision pair is chosen to undergo an inelastic collision with probability (\cite{boyd_schwartzentruber_2017}, Eq. 6.93),\begin{equation}
    \frac{ \zeta_{tr} + \zeta_{rot}}{\zeta_{tr} Z_{rot} }.
\end{equation}

If selected, the particles will be given a new translational energy selected from the correct equilibrium distribution. The remaining collision energy is then partitioned between the rotational energies of the molecules.

We require the equilibrium distribution not in the bulk of the gas, but conditional on particles having been selected to collide. For an energy mode $\epsilon$ with $\zeta$ degrees of freedom this is given by (\cite{boyd_schwartzentruber_2017}, 6.68):\begin{equation}
    f( \epsilon; T ) = A \epsilon ^{\zeta - 1}e^{-\frac{\epsilon}{kT}}.
\end{equation} 
By comparison with the same distribution derived for a VHS gas, this has effective translational degrees of freedom $\zeta_{tr}=5-2\omega$. If we then consider only translational and rotational energy in a collision with total energy $E_{c}$, Boyd and Schwartzentruber \cite{boyd_schwartzentruber_2017} derive the distribution of post-collision translational energy $e'$ for a given total energy $E_c$ in a VHS gas with viscosity exponent $\omega$ as,\begin{equation}
    P(e'\lvert E_c)=Ce'^{\frac{3}{2}-\omega}\left(E_{c}-e'\right)^{\zeta_{rot}-1}.\label{eqn:post_coll_tr}
\end{equation}
An acceptance rejection procedure is used to draw from this distribution. The total rotational energy available to the particles is then $E'_{rot}=E_c-e'$. The distribution of the rotational energy of the first particle is,\begin{equation}
    P({\epsilon'}_{rot,1}\lvert E'_{rot})\propto{E'}_{rot,1}^{\frac{\zeta_{rot}}{2}-1}\left(E'_{rot}-E'_{rot,1}\right)^{\frac{\zeta_{rot}}{2}-1}.\label{eqn:post_rot}
\end{equation}
So an additional acceptance rejection step draws the energy of the first particle from this distribution, with the remainder given to the second.

\subsection{DMS}
\label{sec:DMS}
In the DMS procedure, the outcome of each collision is determined by Classical Trajectory Calculation (CTC) i.e. integrating Newton's equations of motion with a given interatomic potential. This is intended to mirror the microscopic dynamics of the gas. The scattering angle $\chi$ and the final rotational energies $E'_{rot,1}, E'_{rot,2}$ are calculated as a function of the dimensionless impact parameter $b^*=\frac{b}{\sigma_{LJ}}$, translational collision energy $e^*=\frac{e}{\epsilon_{LJ}}$, and dimensionless rotational energies $E^*_{rot,1}=\frac{E_{rot,1}}{\epsilon_{LJ}}$, $E^*_{rot,2}=\frac{E_{rot,2}}{\epsilon_{LJ}}$.

A collision between two nitrogen molecules is specified by the collision energy $e$, a function of the relative velocity; the impact parameter $b$, the initial separation of the two molecules' centres in the direction perpendicular to their relative velocity; and the rotational energies $E_{rot,1}, E_{rot,2}$ of the molecules. Additionally, the initial orientation of the two molecules, and the direction of their angular momentum vectors must also be specified. This amounts to a choice of six angles, $\boldsymbol{\theta}\in[0,2\pi)^6$. 

Since in the DMS method the positions assigned to particles during CTC do not correspond to any underlying physical particles, the impact parameter $b$ and the initial molecular orientations must be chosen at random. We seek to model the distribution of collision outcomes after marginalising over the angular orientations. We therefore define a vector of the pre-collision quantities as \begin{equation}
    I=(e,b,E_{rot,1},E_{rot,2}). \label{eq:i_def}
\end{equation}

For two diatomic molecules, the collision outcome is specified given the collision angle $\chi\in[0,\pi]$, the new kinetic energy of the particles $e'$, and the new internal energies of each particle, $E_{rot,1}'$ and $E_{rot,2}'$. Equivalently, since the total energy is conserved by the collision, we can give $\chi$, the proportion of the total energy in post-collision kinetic energy, \begin{equation}
    R=\frac{e'}{e+E_{rot,1}+E_{rot,2}},
\end{equation} and the proportion of the post-collision rotational energy distributed to (w.l.g) the first particle, \begin{equation}
    r=\frac{E_{rot,1}'}{E_{rot,1}'+E_{rot,2}'}.
\end{equation} We will refer to these quantities collectively as the post-collision quantities, and define the vector \begin{equation}
    X=(\frac{\chi}{\pi},R,r), \label{eq:x_def}
\end{equation} with the collision angle normalised since it is convenient to have all output variables in the interval $[0,1]$.

We also define the pre-collision energy proportions,\begin{equation}
\begin{split}
    R' &= \frac{e}{e+E_{rot,1}+E_{rot,2}},\\
    r' &= \frac{E_{rot,1}}{E_{rot,1}+E_{rot,2}}.
    \end{split}
\end{equation}

Once $\chi$ and the new kinetic energy $e'$ have been calculated, the post-collision relative velocity $g'$ is obtained from the pre-collision value $g$ as follows \cite[Equation 2.22]{bird_book}:\begin{align}
\label{eqn:collision}
    g'_x &= \cos(\chi)g_x + \sin(\chi)\sin(\epsilon)\left(g_y^2+g_z^2\right)^{\frac{1}{2}},\\
    g'_y &= \cos(\chi)g_y + \sin(\chi)\frac{\lvert g\rvert g_z\cos(\epsilon)-g_xg_y\sin(\epsilon)}{(g_y^2+g_z^2)^{\frac{1}{2}}},\\
    g_z'&= \cos(\chi)g_z - \sin(\chi)\frac{\lvert g\rvert g_y\cos(\epsilon)+g_xg_z\sin(\epsilon)}{(g_y^2+g_z^2)^{\frac{1}{2}}},
    \label{eqn:post_collision}
\end{align}
where $\epsilon$ is an angle which may be chosen uniformly at random due to the rotational symmetry of the collision around the axis of the relative velocity. The relative velocity vector is then rescaled to have the correct magnitude $g'\gets \frac{g'}{\lvert g\rvert}2\sqrt{\frac{e'}{m}}$.

To specify the DMS algorithm we require a model for the cross-section, a method of choosing the impact parameter $b$ and orientations $\boldsymbol{\theta}$ for each collision, and a deterministic map $(I,\boldsymbol{\theta})\mapsto X$. Such a map is provided by the CTC procedure detailed in section~\ref{sec:traj_calc}. The orientations $\boldsymbol{\theta}$ are chosen uniformly at random. However, since the molecular orientations are sampled randomly for each collision, the simulation can equivalently be carried out by sampling from the distribution of collision outcomes conditional on the reduced pre-collision state. This distribution, $P(X\lvert I)$, which is marginalised over the molecular orientations, can then be sampled to carry out the collision. The advantages of this point of view are discussed further in \Cref{sec:MDN}. This is the approach taken in the ML-DMS method described in~\Cref{sec:ML_models}.

The cross section used for the null-collision procedure is determined by the maximum impact parameter resulting in an appreciable collision \cite{MD_review}, \begin{align}
    \sigma=\pi b_{max}^2,\\
    b_{max} = B\sigma_{LJ}.
\end{align}
In practice the constant $B$ is tuned for each simulation, by increasing the value until the results no longer change. If $B$ is set too small, too few collisions will take place and the results will be incorrect. The results are not sensitive to $B$ once it is sufficiently large, however setting it too high results in computational inefficiency since many collisions are simulated at high impact parameters where the effect of a collision is negligible. 
Once particles are selected for collision, the impact parameter used is chosen to be consistent with the cross section, i.e. $b=\xi^{\frac{1}{2}}b_{max}$ with $\xi$ sampled from a standard uniform random variable. 
\subsubsection{Trajectory Calculations}\label{sec:traj_calc}
Nitrogen molecules are represented as pairs of atoms, so each trajectory calculation contains four atoms, each interacting with a Lennard-Jones potential,\begin{align}
    \dot{x_i}&=v_i,\\
    m_i\dot{v_i}&=\sum_j\frac{\partial\phi(\lvert x_i-x_j\rvert)}{\partial r},\\
    \phi(r) &= 4\epsilon_\mathrm{LJ}\left(\left(\frac{\sigma_\mathrm{LJ}}{r}\right)^{12}-\left(\frac{\sigma_\mathrm{LJ}}{r}\right)^{6}\right),
\end{align} for $i=1,2,3,4$.  For nitrogen, $\epsilon_\mathrm{LJ}=47.22k_B$, $\sigma_\mathrm{LJ}=\SI{3.17}{\angstrom}$. Trajectory calculations are carried out using the velocity Verlet integrator with a timestep size of \qty{1}{\femto\second}. The particle positions and velocities are updated at each timestep according to,\begin{align}
    x_i(t+\Delta t)&=x_i(t)+v_i(t)\Delta t + \frac{f_i^1}{2m_i}\Delta t ^2,\\
    v_i(t+\Delta t) &=v_i(t) +\frac{f_i^1+f_i^2}{2m_i}\Delta t + \Delta v_i.
\end{align}
with forces estimated at the start and end of the timestep,\begin{align}
    f_i^1 &= \sum_j\frac{\partial\phi(\lvert x_i(t)-x_j(t)\rvert)}{\partial r} + \Delta f^1_i,\\
    f_i^2 &= \sum_j\frac{\partial\phi(\lvert x_i(t+\Delta t)-x_j(t+\Delta t)\rvert)}{\partial r}.
\end{align} The correction terms $\Delta f ^{1}_i$ and $\Delta v_i$ are calculated using the RATTLE algorithm \cite{RATTLE} in order to achieve the correct fixed bond length at the next timestep. In nitrogen molecules this is set to \SI{1.097}{\angstrom}. This algorithm involves an iterative procedure at each step to find constraint forces which will keep the atoms in each molecule at a fixed bond length, and an adjustment to their velocities which constrains the radial component of their velocity to zero.

In order to select a random orientation for each molecule, the initial positions of the atoms in each molecule are chosen as a random displacement from the molecule's centre of mass. The magnitude of the displacement is fixed at half the bond length, and so it remains to choose uniformly a direction on the unit sphere. From standard independent uniform random variables $\zeta_i$, the point is specified in spherical co-ordinates as:\begin{align}
    \varphi&=2\pi \zeta_1,\\
    \vartheta&=\arccos(2\zeta_2-1).
\end{align}
Having chosen an orientation for the molecule, an orientation for the initial angular velocity must also be chosen as $\eta=2\pi \zeta_3$. The trajectory calculations are initialised and post-processed following \cite{NORMAN2013153}:
\begin{itemize}
    \item One particle is initially placed at the origin, with the other particle at $x$ position $D_{cutoff}=\max(4.0,1.5B)\sigma_{LJ}$, displaced by a distance $b$ from the $x$-axis at an angle $\epsilon$ chosen uniformly at random. 
    \item The molecules are each given a random initial orientation, and initial rotational velocities corresponding to their rotation energies.
    \item The particles are given a relative velocity $g = \sqrt{\frac{2e}{\mu}}$ along the x-axis.
    \item The simulation is terminated when the particles again reach a distance of $D_{cutoff}$ apart, or when the trajectory time reaches the DSMC timestep, and the post-collisional quantities are calculated.\begin{itemize}
        \item The collision angle $\chi$ is calculated as the angle between the $x-$axis and the final velocity of the particle initially at the origin.
        \item The final kinetic energy is calculated from the relative velocity of the molecules' centres of mass.
        \item The final rotational energies of each particle are calculated using the final rotational velocities of each molecule about its centre of mass.
    \end{itemize}
\end{itemize}

\section{Machine Learning Collision Model}
\label{sec:ML_models}

In order to replace the CTC procedure set out in Section~\ref{sec:traj_calc} with a machine learning model, we formulate the problem as conditional density estimation, by attempting to learn and sample from a model for the distribution of collision outcomes $P(X\lvert I)$ as defined in \Cref{eq:i_def,eq:x_def}.

\subsection{Sensitivity to Initial Conditions and Chaotic Scattering}
\label{sec:chaotic_scattering}

In CTC-DMS, each collision is fully determined by the DSMC pre-collision state $(e^*, b^*, E_{\mathrm{rot},1}, E_{\mathrm{rot},2})$ together with six angles that set the initial orientation and rotation plane of each molecule. These angles are drawn at random for every collision.

The deterministic outcomes of molecular collisions can depend sensitively on the initial conditions, particularly when the molecules undergo long-lived interactions. This behaviour has been studied in the literature on chaotic scattering, where trajectories may become temporarily trapped in the interaction region, giving rise to highly irregular scattering functions with fractal structure \cite{tiyapan1994,barr2009,lin2013}. Chaotic scattering has been demonstrated in classical atom-diatom collisions, including models in which the diatomic molecule is treated as a rigid rotor \cite{barr2009}.

\begin{figure}
  \centering
  \begin{subfigure}[t]{0.60\linewidth}
    \centering
    \includegraphics[width=\linewidth]{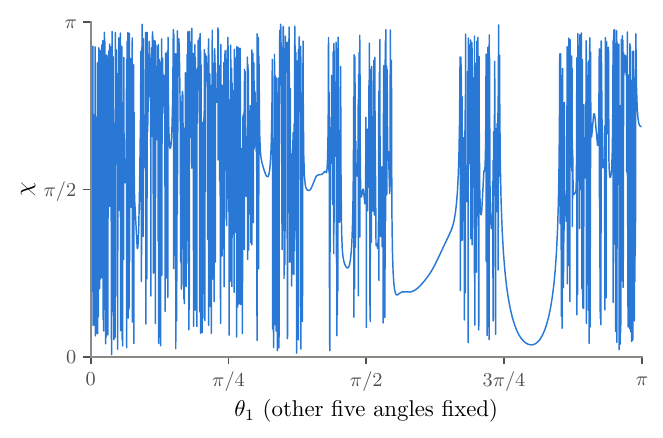}
    \caption{Deflection angle $\chi$ as a function of the polar angle
      $\theta_1$ of molecule~1, with the other five orientation angles held
      fixed.}
    \label{fig:ic_map}
  \end{subfigure}\hfill
  \begin{subfigure}[t]{0.38\linewidth}
    \centering
    \includegraphics[width=\linewidth]{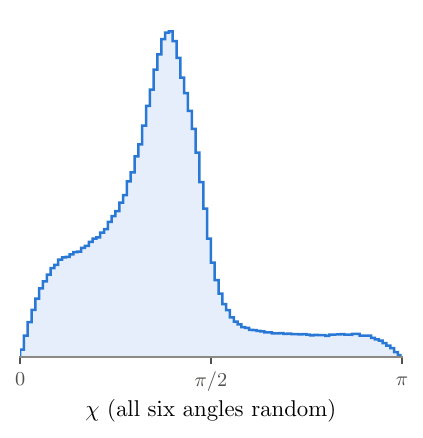}
    \caption{Distribution of $\chi$ with all six orientation angles drawn at
      random (\num{1000000} trajectories).}
    \label{fig:ic_dist}
  \end{subfigure}
  \caption{CTC collision outcomes at fixed $e^* = 2$, $b^* = 1$ and
    $E_{\mathrm{rot},1} = E_{\mathrm{rot},2} = e/2$.}
  \label{fig:ic_sensitivity}
\end{figure}

We observe a similarly sensitive dependence on initial conditions in our CTC calculations for nitrogen. With the collision energies, impact parameter and five of the six angles held fixed, the deflection angle $\chi$ can be very sensitive to the remaining angle (Fig.~\ref{fig:ic_map}), but the distribution of $\chi$ over random orientations is comparatively smooth (Fig.~\ref{fig:ic_dist}).

\begin{figure}
    \centering
    \includegraphics[width=\linewidth]{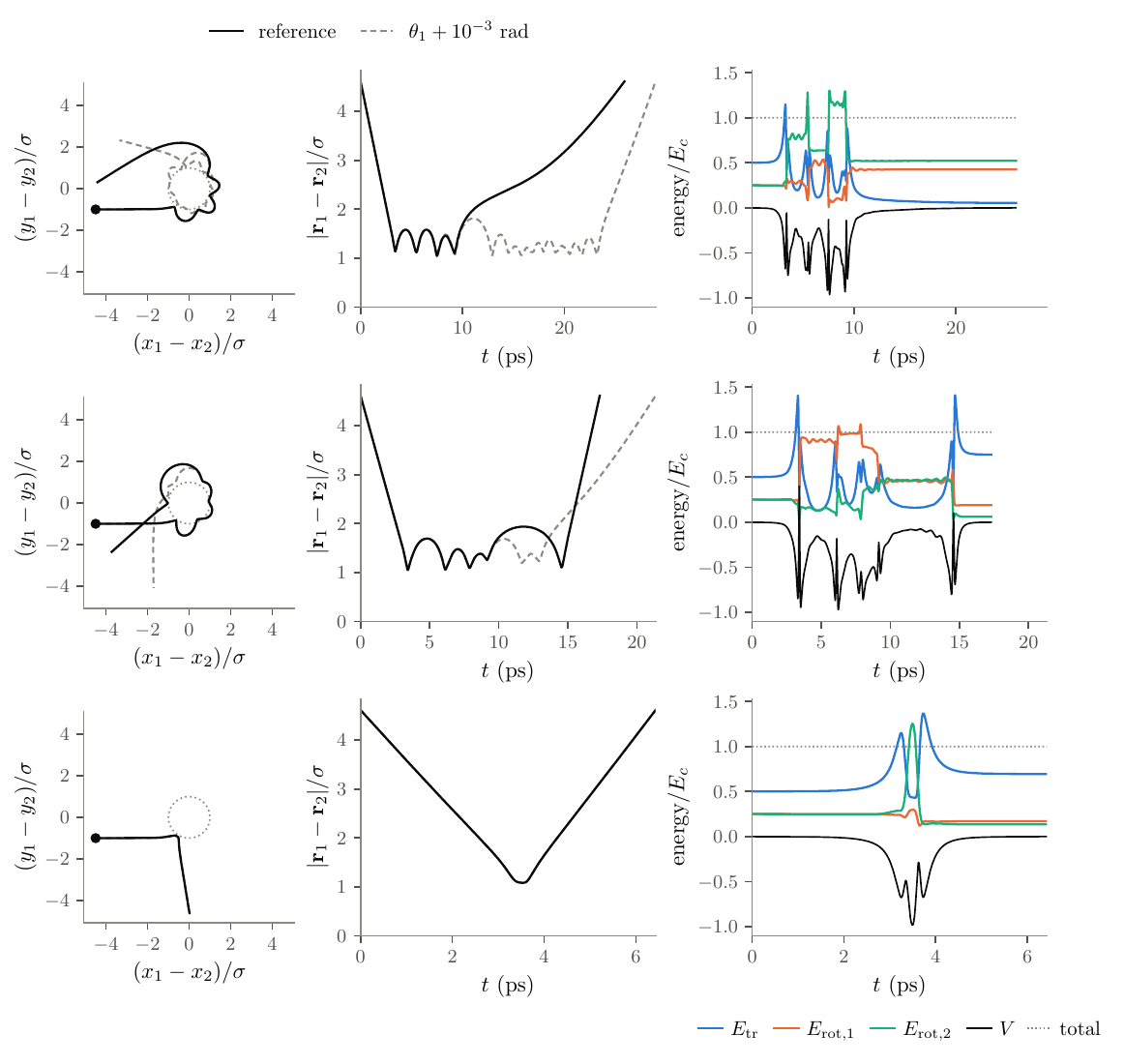}
    \caption{%
Sensitivity of classical collisions to the initial molecular orientation at $e^* = 2$, $b^* = 1$. Each row compares a reference collision (solid) with one whose initial orientation angle $\theta_1$ is perturbed by \SI{0.001}{\radian} (dashed). The columns show the projection of the relative centre-of-mass trajectory onto the initial collision plane, the centre-of-mass separation against time, and the translational, rotational and intermolecular potential energies of the reference collision, normalised by the collision energy $E_c$. The fist two cases undergo multiple close encounters, and the perturbation changes the scattering angle significantly, whereas the final case has a single short interaction and exhibits smoother dependence on the initial angle.
}
    \label{fig:trajectory_sensitivity}
\end{figure}

The sensitivity to initial conditions is particularly strong at low collision energies, where for some initial conditions the molecules can enter relatively long-lived orbiting trajectories. Figure~\ref{fig:trajectory_sensitivity} shows examples of collisions with slightly different initial molecular orientations. In some cases, the molecules undergo several close encounters, with energy exchanged repeatedly between translational and rotational modes. Small changes in the initial orientation can produce substantial differences in the resulting trajectories and collision outcomes. By contrast, collisions involving a single short interaction show much less sensitivity to the initial orientation. 

Learning the deterministic map would therefore be considerably more challenging than learning the distribution of outcomes required by the particle simulation. However, because the orientations are sampled  for every collision in a stochastic method, the details of this complex map are not required. Only the distribution of outcomes conditional on the reduced pre-collision state is needed in the simulation. It is this distribution that the ML model learns.

\subsection{DMS with Mixture Density Network}
\label{sec:MDN}

The parametrisation of the collision outcomes as
$X = (\chi/\pi, R, r)$ ensures exact conservation of momentum
and energy. Given the pre-collision total energy
\begin{equation}
    E_c = e + E_{\mathrm{rot},1} + E_{\mathrm{rot},2},
\end{equation}
the sampled values of $R,r \in [0,1]$ determine the
post-collision energies as
\begin{align}
    e' &= R E_c, \\
    E'_{\mathrm{rot},1} &= r(1-R)E_c, \\
    E'_{\mathrm{rot},2} &= (1-r)(1-R)E_c.
\end{align}
Consequently,
\begin{equation}
    e' + E'_{\mathrm{rot},1} + E'_{\mathrm{rot},2}
    = E_c,
\end{equation}
so energy is conserved exactly. Momentum conservation follows
from the centre-of-mass reconstruction of the post-collision
velocities in \Cref{eqn:cmass_frame}, since
\begin{equation}
    m\boldsymbol{v}'_1 + m\boldsymbol{v}'_2
    = m\boldsymbol{v}_1 + m\boldsymbol{v}_2.
\end{equation}
These conservation properties are therefore independent of
the accuracy of the learned conditional distribution.

We model the distribution as a mixture of $K=10$ Gaussian components, with weights, means and covariances which depend on the pre-collision state via a neural network. This model is the Mixture Density Network (MDN) \cite{bishop, kruse2020}, 
\begin{equation}
    P(\hat{X}\mid \hat{I}) =  \sum_{i=1}^K\omega_i(\hat{I})\left(2\pi\right)^{-\frac{3}{2}}\lvert \Sigma_i(\hat{I})\rvert^{-\frac{1}{2}}\exp\left(-\frac{1}{2}(\hat{X}-\mu_i(\hat{I}))^\top\cdot\Sigma_i^{-1}(\hat{I})\cdot(\hat{X}-\mu_i(\hat{I}))\right),
    \label{eqn:mdn_likelihood}
\end{equation}
with the $i-$th Gaussian component having a weight $\omega_i$ such that  $\sum_{i=1}^K\omega_i=1$, mean $\mu_i\in \mathbb{R}^3$ and covariance matrix $\Sigma_i\in\mathbb{R}^{3\times3}$. The ``pre-processed'' input vector is $\hat{I}=(e^*,b^*,E^*_{rot,1},E^*_{rot,2},R',r')$, with the pre-collision energy proportions as well as the normalised energies. These extra inputs are included since the distribution of collision outcomes should often have a peak at $R=R'$ and $r=r'$, and we observe that giving the model access to these quantities improves the quality of the predictions.

The weights, means and covariance matrix are taken to be the outputs of a neural network consisting of three fully-connected layers, each with $N_{hidden}=128$ neurons and $\text{SiLU}$ activations, followed by a separate linear output layer for each output. The $\omega_i$ are constrained to sum to unity using the softmax function.  Explicitly, the architecture is: \begin{align}
    H^1 &= \text{SiLU}(W^1\hat{I}+b^1),\\
    H^2 &= \text{SiLU}(W^2H^1+b^2),\\
    H^3 &= \text{SiLU}(W^3H^2+b^3),\\
    \omega &= \text{softmax}(W^\omega H^3+b^\omega), \\
    \mu &= W^\mu H^3+b^\mu,\\
    U &=W^\Sigma H^3+b^\Sigma.
\end{align}
The SiLU activation function is defined by,\begin{equation}
    \text{SiLU}(x)=\frac{x}{1+e^{-x}}.
\end{equation}

We follow \cite{kruse2020} in parametrising the covariance matrix via the Cholesky decomposition of its inverse,\begin{equation}
    \Sigma_i^{-1}(\hat{I})=\bar{U}_i^\top(\hat{I})\bar{U}_i(\hat{I}),
\end{equation}
 for an upper triangular matrix $\bar{U}_i$ with strictly positive diagonal elements. 
The above network outputs an unconstrained upper triangular matrix $U_i$, which is then used as follows to define $\bar{U}_i$, 
\begin{equation}
    (\bar{U}_i)_{jk}=\begin{cases}
        (U_i(\hat{I}))_{jk}, \text{ off diagonal,}\\
        \exp((U_i(\hat{I}))_{jk}),\text{ on diagonal}.
    \end{cases}
\end{equation}
 Samples can be obtained from standard three-dimensional Gaussian random variables by generating $\omega_i, \mu_i, U_i$ from the inputs, and choosing one component $i$ with probability $\omega_i$.
We then draw $\hat{X}=\mu_i+L_i\cdot \eta$, with $\eta$ drawn from a 3D standard normal distribution.
$L_i $ is chosen to factorise the covariance matrix, $\Sigma_i=L_iL_i^\top$. Since $\bar{U}_i$ is the Cholesky root of the inverse of the covariance matrix, we can take $L_i=\bar{U}_i^{-\top}$.
Finally, since $\hat{X}\in \mathbb{R}^3$, while we require $X\in[0,1]^3$, we constrain the output using the sigmoid function as $X = (1+\exp{(-\hat{X})})^{-1}$. In practice sampling is carried out using the PyTorch library's MixtureSameFamily class.

\subsection{Offline Trained Model}\label{sec:offline}
In principle the distribution of collision outcomes for a given pre-collision state is fixed, given the intermolecular potential. It would therefore be desirable to train a single model to learn this distribution in advance, and use it to evaluate collisions in all future simulations, incurring a single fixed training cost. This is called offline model training. However, we observed that a model trained offline on a pre-generated dataset did not accurately reproduce CTC-DMS at all the conditions considered for the 1D shock problem. A dataset of 3,000,000 collision events was sampled with collision energies drawn from the log-uniform distribution with $e^*<2000$. The maximum kinetic energy was chosen to include the maximum observed in a Mach 12.9 shock at $T_L=\qty{196}{\kelvin}$. The rotational energy fraction and the split between molecules was then drawn from the beta distribution.

\begin{figure}
    \centering
    \begin{subfigure}{0.8\linewidth}
        \includegraphics[width=\linewidth]{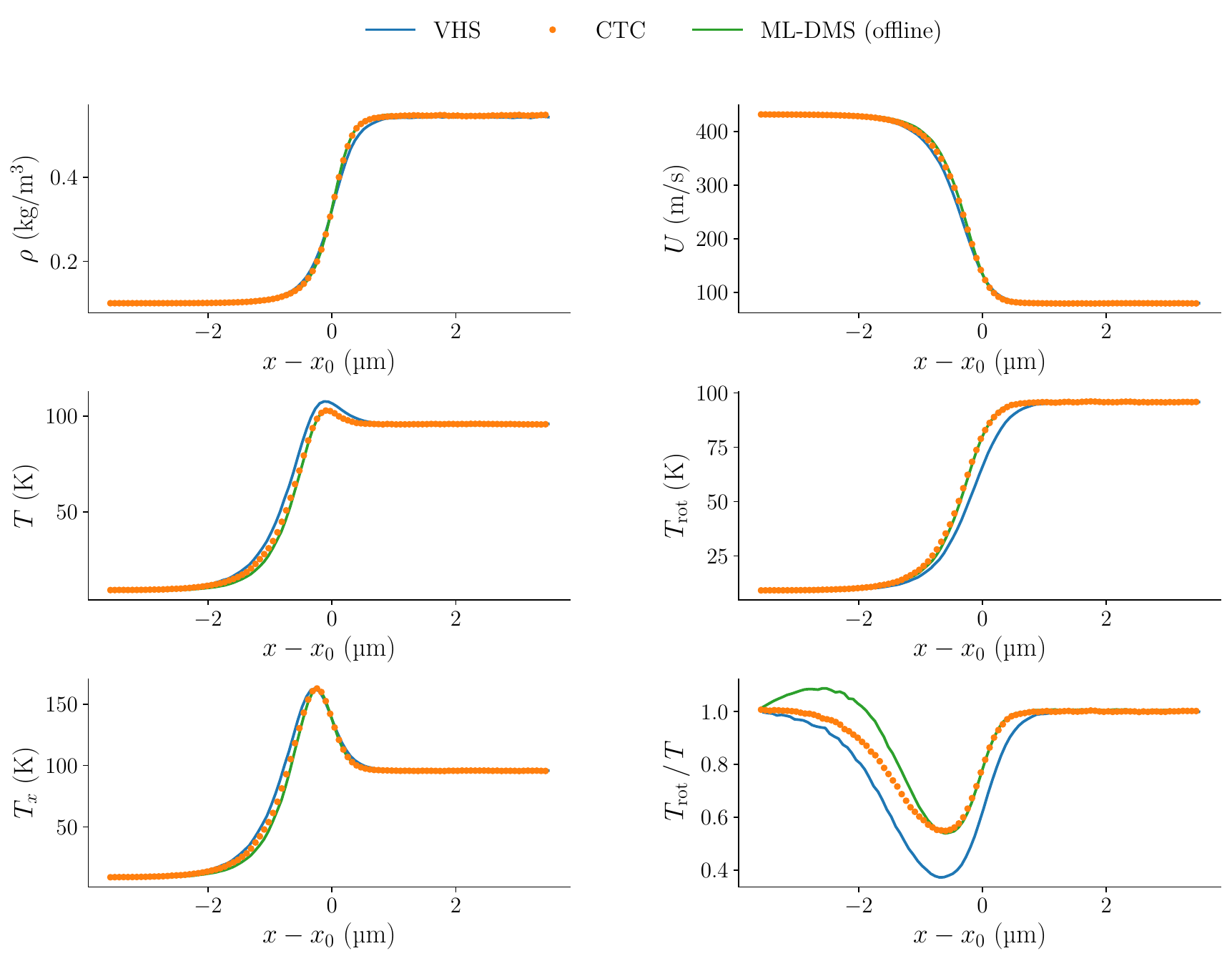}
        \caption{$T_L=\qty{9.15}{\kelvin}$, Mach 7.0.}
    \end{subfigure}
    \begin{subfigure}{0.8\linewidth}
        \includegraphics[width=\linewidth]{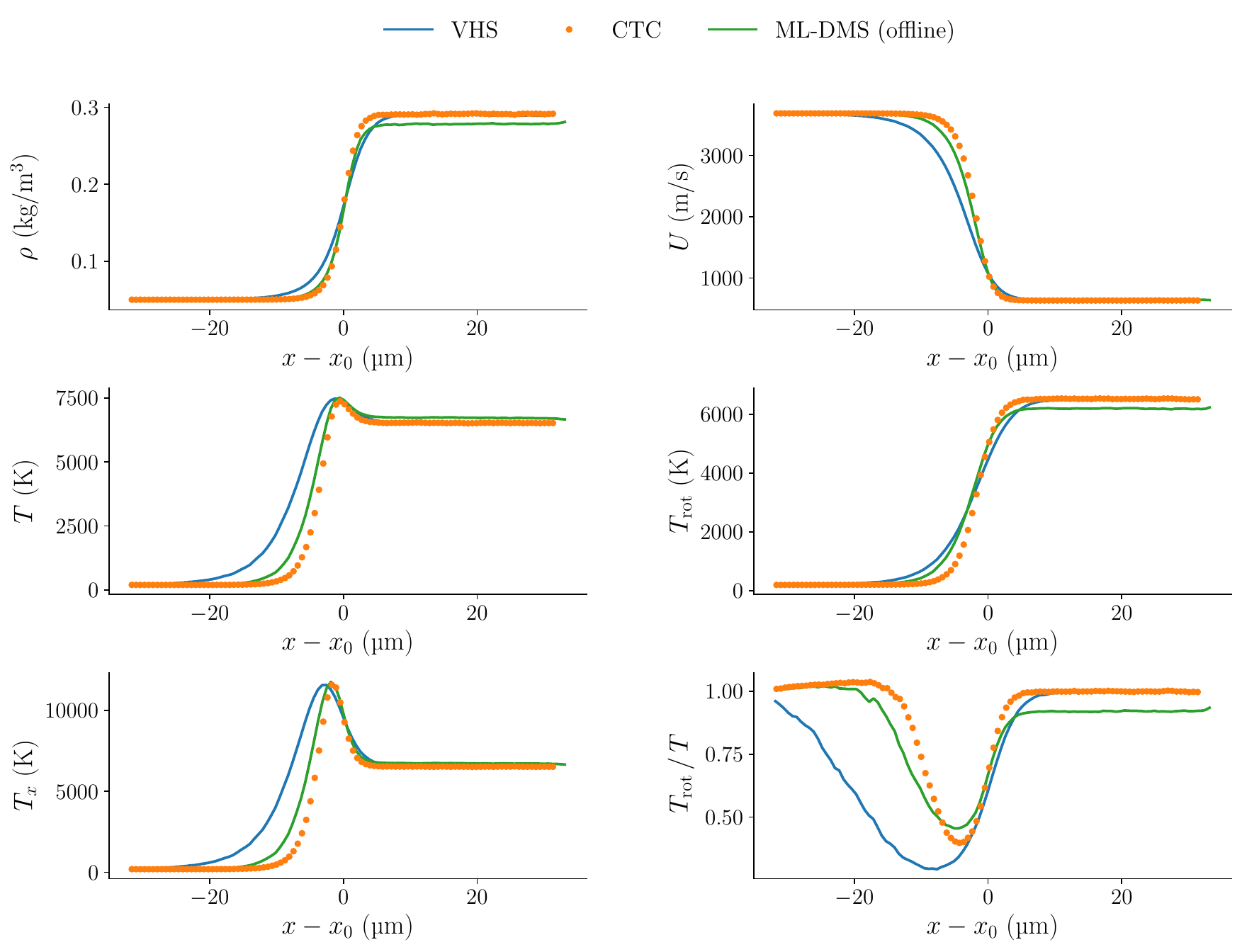}
        \caption{$T_L=\qty{196}{\kelvin}$, Mach 12.9.}
    \end{subfigure}

    \caption{Evaluation of offline trained model. The model performs well on a case well within its training dataset at low collision energies, but fails to generalise to a higher energy case.}
    \label{fig:offline_shocks}
\end{figure}

An MDN with the same hyperparameters as in the online case (\Cref{table:Hyperparams}) was trained for 500 epochs on this dataset, achieving excellent train and validation accuracy. The model was then evaluated at a range of Mach numbers and free-stream temperatures. The model was able to achieve excellent accuracy on some cases such as Mach 7, $T_L=\qty{9.15}{\kelvin}$, however it failed to generalise and predict shock structure at Mach 12.9, $T_L=\qty{196}{\kelvin}$ (\Cref{fig:offline_shocks}). 

\begin{table}
\centering
\begin{tabular}{ ccc } 
 \toprule
Hyperparameter& Description &Value \\ 
 \midrule
 $\alpha_0$ &Initial learning rate&  \qty{3e-4}{} \\
 $\alpha_{final}$ &Final learning rate&  \qty{3e-5}{} \\
 $w$ & Weight decay parameter & \qty{1e-5}{} \\
 $N_{train}$ & Max number of CTC samples in training buffer & 500,000 \\
 $N_{epochs}$ & Training epochs per timestep & 50 \\
 $N_{steps}$ & Number of steps for which training is carried out & 10 \\
 $m$ & Mini-batch size & 2048 \\
 K & Number of Gaussian components & 10 \\
 -- & Number of hidden layers & 3 \\
 -- & Neurons per layer & 128\\
   --  & Activation Function & SiLU \\
    
 \bottomrule
\end{tabular}
\caption{Training hyperparameter values used in the online ML-DMS method. } \label{table:Hyperparams}
\end{table}

\subsection{Online Training}

The computational efficiency of a learned collision model depends not only on the cost of inference, but also on the number of CTC evaluations required to generate its training data. Since the distribution of collision energies and rotational states varies significantly between flow regimes, constructing a representative offline dataset across a broad range of conditions may be expensive. We therefore train the MDN in situ, using collision data generated during an initial phase of the simulation. This focuses the model training on the collisions encountered in the flow under consideration, rather than requiring the model to learn accurately over a much broader input domain. An example of the difficulties encountered with a broadly sampled offline dataset is given in \Cref{sec:offline}.

In the online ML-DMS method, the MDN is initially trained in situ during the first $N_{steps}$ simulation steps. During these steps, collision events are evaluated using CTC. The pre- and post-collision states $(\hat{I},\hat{X})$ are appended to a first-in-first-out training buffer containing at most $N_{train}=$ 500,000 samples.

After each timestep during this initial phase, the model is updated using the training data in the buffer. $N_{epochs}=50$ training epochs, or full passes through the dataset, are carried out. For each epoch the entire buffer is trained on. It is shuffled and divided into minibatches of size $m$. The MDN parameters are updated using the adaptive stochastic gradient descent algorithm AdamW \cite{adamw} to minimise the negative log-likelihood of the observed data. One gradient descent update is carried out for each minibatch. 

During the short initial training phase, the particles evolve as in CTC-DMS. After this period, the MDN parameters are held fixed and all subsequent collisions are modelled by evaluating the MDN for each collision event to generate the conditional post-collision distribution, then sampling an outcome.

The loss function used during training at the $k-$th stochastic gradient descent step is the negative log likelihood (NLL) of the training data,\begin{equation}
    L(\theta)=\frac{1}{m}\sum_{i=1}^m -\log P(\hat{X}_i\lvert \hat{I}_i), 
    \label{eqn:mdn_loss}
\end{equation} 
with the likelihood defined by Equation~\ref{eqn:mdn_likelihood}. The loss and its gradient are evaluated using the PyTorch open source framework.

\begin{figure} 
    \centering
    \resizebox{!}{0.45\textheight}{
    \begin{tikzpicture}[
        >=Latex,
        node distance=0.8cm and 0.85cm,
        box/.style={
            draw,
            rounded corners,
            align=center,
            minimum width=2.5cm,
            minimum height=0.85cm,
            font=\small
        },
        title/.style={
            font=\bfseries,
            align=center
        },
        arrow/.style={
            ->,
            thick
        },
        phase/.style={
            draw,
            dashed,
            rounded corners,
            inner sep=0.35cm
        }
    ]


    \node[title] (title1)
        {(a) Initial training phase: CTC-DMS};

    \node[box, below=0.5cm of title1] (pair1)
        {Accepted\\collision pair};

    \node[box, right=of pair1] (input1)
        {Pre-collision state\\$\hat I$};

    \node[box, right=of input1] (ctc)
        {Classical Trajectory\\Calculation};

    \node[box, right=of ctc] (outcome1)
        {Collision outcome\\$\hat X$};

    \node[box, below=of outcome1] (update1)
        {Update particle\\state};

    \node[box, below=of ctc] (buffer)
        {Store $(\hat I,\hat X)$\\in training buffer};

    \node[box, below=of input1] (train)
        {Train MDN\\by minimising NLL};

    \draw[arrow] (pair1) -- (input1);
    \draw[arrow] (input1) -- (ctc);
    \draw[arrow] (ctc) -- (outcome1);
    \draw[arrow] (outcome1) -- (update1);

    \draw[arrow] (input1) -- (buffer);
    \draw[arrow] (outcome1) -- (buffer);
    \draw[arrow] (buffer) -- (train);

    \node[
        phase,
        fit=(title1)(pair1)(input1)(ctc)(outcome1)(update1)(buffer)(train)
    ] (trainingphase) {};


    \node[
        below=0.9cm of trainingphase.south,
        anchor=north,
        align=center,
        font=\small
    ] (transition)
    {\textbf{After $N_{\mathrm{steps}}=10$ simulation steps:}\\
     freeze MDN parameters};

    \draw[arrow]
        (trainingphase.south)
        -- (transition.north);


    \node[
        title,
        below=2cm of transition.west,
    ] (title2)
        {(b) Surrogate phase: ML-DMS};

    \node[box, below=0.45cm of title2] (pair2)
        {Accepted\\collision pair};

    \node[box, right=of pair2] (input2)
        {Pre-collision state\\$\hat I$};

    \node[box, right=of input2] (mdn)
        {Evaluate MDN\\$P(\hat X \mid \hat I)$};

    \node[box, below=of mdn] (sample)
        {Sample collision\\outcome $\hat X$};

    \node[box, left=of sample] (update2)
        {Collision update};

    \draw[arrow] (pair2) -- (input2);
    \draw[arrow] (input2) -- (mdn);
    \draw[arrow] (mdn) -- (sample);
    \draw[arrow] (sample) -- (update2);

    \node[
        phase,
        fit=(title2)(pair2)(input2)(mdn)(sample)(update2)
    ] (inferencephase) {};

    \draw[arrow]
        (transition.south)
        -- (inferencephase.north);

    \end{tikzpicture}
    }
    \caption{
        Schematic of the ML-DMS workflow.
        During the initial training phase, accepted collisions are
        evaluated using CTC and used both to advance the simulation
        and to train the MDN. After $N_{\mathrm{steps}}$ simulation
        steps, the MDN parameters are frozen and subsequent collision
        outcomes are sampled from the learned conditional distribution.
        The sampled collision outcome is used to construct a
        post-collision state that conserves momentum and total energy.
    }
    \label{fig:ml_dms_workflow}

\end{figure}
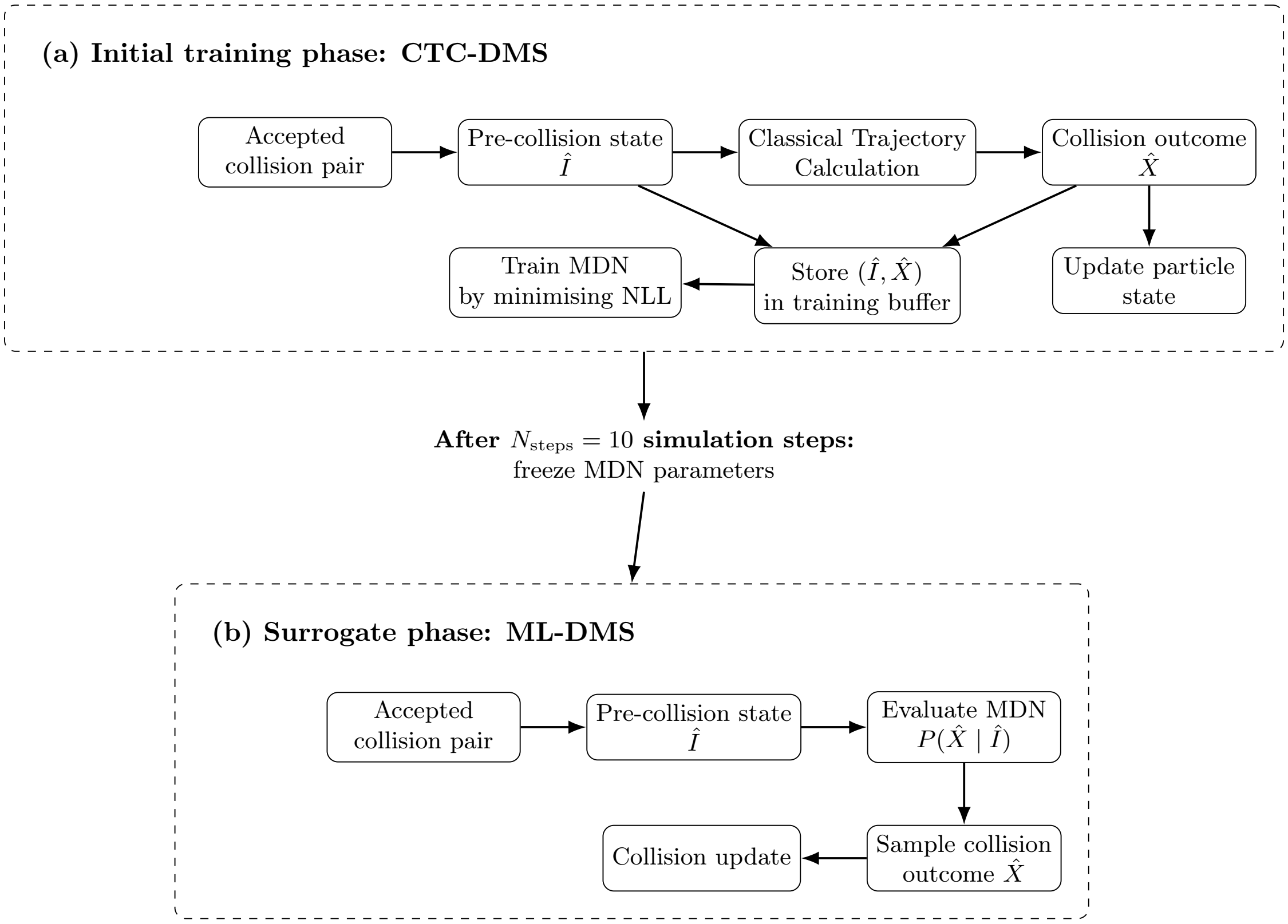

MDN parameters are updated using the AdamW algorithm \cite{adamw}, a variant of Adam \cite{adam} which incorporates weight decay for regularisation. We use a weight decay parameter $w=\qty{1e-5}{}$ and base learning rate which is scheduled to decay according to, 
\begin{equation}
    \alpha(l) = \alpha_0\frac{A}{A+l},
\end{equation}
where $l$ is the total number of epochs so far, and the constant $A$ was set in order for the initial learning rate $\alpha_0=\qty{3e-4}{}$
to decay to a value $\alpha_{\mathrm{final}}=\qty{3e-5}{}$ at the final epoch. To reduce sensitivity to fluctuations in the training loss, the model used for collision evaluations after the final training step is that which achieved the lowest training loss during the final training step.

To summarise, the MDN parameters and particle positions $X$, velocities $V$ and internal energies are updated at the $n$-th step of the simulation as follows:

\begin{itemize}
    \item Collision pairs are chosen according to the DSMC algorithm.
    \item If $n\leq N_{steps}$, \begin{itemize}
        \item Accepted collisions are evaluated with CTC and collision outcomes appended to the training buffer.
        \item Particle velocities and internal energies are updated with the CTC outcome.
        \item $N_{epochs}$ training epochs are performed on the current buffer. For each epoch, for each minibatch:\begin{itemize}
        \item[$\diamond$] The loss function $L$ is evaluated using the MDN model with parameters $\theta$.
        \item[$\diamond$] The gradient $\eta=\nabla_\theta L$ is evaluated using automatic differentiation.
        \item[$\diamond$] $\theta \gets (1-\lambda)\theta-\alpha(l)\eta$ with weight decay and adaptive learning rate depending on the total number of training epochs $l$.
    \end{itemize}
    \end{itemize}
    \item If $n> N_{steps}$, \begin{itemize}
        \item The MDN is evaluated for each accepted collision.
        \item Collision outcomes $(\chi,R,r)$ are sampled from the resulting distribution.
        \item Particle velocities and internal energies are updated with the sampled outcome. 
    \end{itemize}
    \item Particles are convected for time $\Delta t$.
\end{itemize}
The online algorithm is summarised in \Cref{fig:ml_dms_workflow}.

\section{Numerical Results - 1D Shock}
\label{sec:numerical_results}

The 1D shock problem is chosen as a stringent test of the models' accuracy at non-equilibrium conditions. The density and velocity profiles to be sensitive to the ML-DMS model's predicted scattering angle, and the structure of the translational and rotational temperature profiles is sensitive to the exchange of energy between rotational and translational modes. 

We evaluate the online ML-DMS method for a wide range of physical conditions, including those corresponding to  prior CTC-DMS \cite{NORMAN2013153} and MD \cite{VZS_n2} studies. The shock is specified by the upstream density $\rho_L$, upstream temperature $T_L$ and Mach number, with downstream density, temperature and bulk velocity determined by the Rankine--Hugoniot conditions with $\gamma=1.4$. We simulate shocks with upstream Mach numbers 1.71, 7.0 and 12.9, at upstream temperatures of $T_L=\qty{9.15}{\kelvin}$, $T_L=\qty{28.3}{\kelvin}$ and $T_L=\qty{196}{\kelvin}$; the complete set of flow conditions we consider is listed in Table~\ref{table:sim_params}.
The case of Mach 7, $T_L=\qty{28.3}{\kelvin}$ corresponds to prior MD simulations \cite{VZS_n2}, which we use to validate the present CTC-DMS implementation, as well as the CTC-DMS in \cite{NORMAN2013153}.

\begin{table}
\centering
\begin{tabular}{ cccccccc } 
 \toprule
$T_L$ (K)& Mach &$\rho_L$ &  Substeps & Domain ($\lambda_{mfp}$)& $b_{max}$ & Timesteps (total) & Timesteps (averaging)\\ 
 \midrule
 9.15 & 1.71 &  0.1 & 10 & 50 & 5.0 & 3000 & 1000\\
 9.15 & 7 &  0.1 & 10 & 50 & 3.0& 1500 & 500\\
 9.15 & 12.9 &  0.05 & 15 & 70 & 3.0& 1500 & 500\\

 28.3 & 1.71 &  0.1 & 10 & 50 & 4.0& 3000 & 1000\\
 28.3 & 7 &  0.1 & 15 &  50 & 3.0& 1500 & 500\\
 28.3 & 12.9 &  0.05 & 15 & 70 & 1.5& 1500 & 500\\

 196 & 1.71 &  0.1 & 20 & 50 & 4.0& 3000 & 1000\\
 196 & 7 &  0.1 & 20 & 50 & 1.5& 1500 & 500\\
 196 & 12.9 &  0.05 & 20 & 70 & 1.5& 1500 & 500\\

 \midrule

 100 & 3 &  0.1 & 20 & 50  & 3.0& 1500 & 500\\
 100 & 15 &  0.05 & 20 & 70 & 1.5& 1500 & 500\\

 300 & 7 &  0.05 & 20 & 70 & 1.5& 1500 & 500\\
 \bottomrule
\end{tabular}
\caption{Complete list of 1D shock test cases presented in this paper along with simulation parameters. Cases below the line are out-of-sample test cases, i.e., ML-DMS hyperparameters were not tuned with reference to the results of these simulations.
} \label{table:sim_params}
\end{table}

Once hyperparameters were selected based on performance at the above conditions, we also simulated ML-DMS \emph{with fixed hyperparameters} to evaluate the robustness of the method to previously unseen flow conditions; these are listed below the horizontal break in \Cref{table:sim_params}. 
Note that there is no traditional in- and out-of-sample data split since ML-DMS training is always carried out online.
At some of these conditions, particularly those at high free-stream temperatures, the assumption of inactive vibrational degrees of freedom may not be physically realistic. These simulations are therefore intended only to validate the robustness of the machine learning algorithm in extreme cases.

We compare online ML-DMS to CTC-DMS and VHS-DSMC using the Larsen--Borgnakke model, the latter with parameters chosen \emph{a priori} from the literature: $\omega=0.88$, $d_\mathrm{ref}=4.5\,\text{\r{A}}$, $T_\mathrm{ref}=\qty{273}{\kelvin}$ and a constant rotational relaxation rate $Z_{\mathrm{rot}}=6$. While these  could be optimized offline against CTC-DMS or MD target data, as in \cite{VZS_n2}, this would give an unfair advantage over online ML-DMS, which does not require precomputed target data.
Our objective is to assess whether the online-optimised ML-DMS collision model can reproduce the predictions of CTC-DMS, rather than to establish the relative accuracy of existing DSMC collision models. We therefore take CTC-DMS as the reference solution, with VHS and Larsen--Borgnakke DSMC included only to provide context for the accuracy of ``off-the-shelf'' DSMC predictions.

\begin{figure}
    \centering
        \includegraphics[height=0.45\textheight]{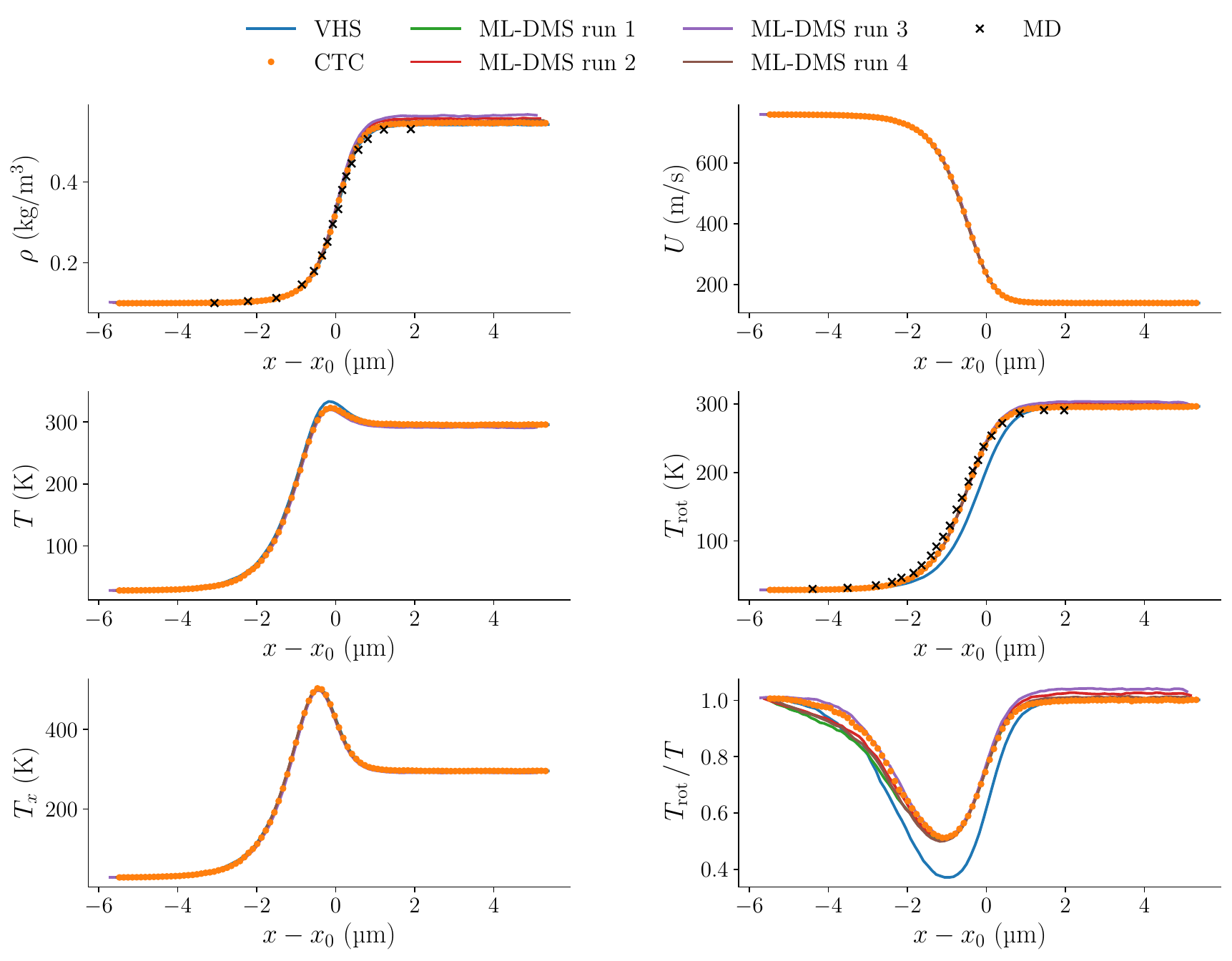}
    \caption{Shock profiles at $T_L=\qty{28.3}{\kelvin}$, Mach 7.0, including MD validation data \cite{VZS_n2}. }
    \label{fig:shock_T28.3_M7}
\end{figure}

All shock simulations are carried out with $N_{cells}=100$ over a spatial domain of size $50-70\lambda_L$, where
\begin{equation}\lambda_L=\frac{m}{\sqrt{2}\rho_L\pi d_{ref}^2\frac{T_L}{T_ref}^{\omega-\frac{1}{2}}}\end{equation}
is the upstream mean free path. All simulations use a constant particle count of $10^6$, which is observed to be sufficient for a smooth shock profile, with particles leaving the domain regenerated using a one-sided Maxwellian with moments given by the shock boundary conditions.
The timestep is $\Delta t = \qty{5e-12}{\second}$. After a transient period of 1000 timesteps (2000 for simulations at Mach 1.71), the flow quantities are averaged for a further 500 (1000) timesteps to produce the shock profile results. Increases in the number of timesteps do not change the resulting shock profiles.
For VHS runs, particles are initially distributed in each half of the domain with the upstream or downstream equilibrium distribution respectively. ML-DMS and CTC-DMS simulations are started from a previously converged VHS solution.
The present CTC-DMS implementation is validated against MD at Mach 7, $T_L=\qty{28.3}{\kelvin}$ \cite{VZS_n2}; see \Cref{fig:shock_T28.3_M7}.
In the following, we report four independent online ML-DMS runs for each case to assess the method's sensitivity to random network initialisation.

\Cref{tab:shock_mae} reports the mean absolute error relative to CTC-DMS for density $\rho$, velocity $U$, translational temperature $T$, streamwise temperature $T_x$ and rotational temperature $T_{rot}$, normalised by the CTC-DMS property jumps across the shock. We give the worst case across the four runs. ML-DMS has smaller errors than VHS-DSMC across most flow conditions, though larger discrepancies occur in weak shocks at low Mach numbers. Since the changes in macroscopic flow quantities are relatively small in these cases, the normalised error is more sensitive to small absolute differences between the models.

\begin{table}
\centering
\resizebox{0.45\textheight}{!}{
\begin{tabular}{llrrrr}
\toprule
Condition & Method & $\rho$ & $U$ & $T_\mathrm{tr}$ & $T_\mathrm{rot}$ \\
\midrule
$T=100$\,K, $M=15$ & VHS & 0.0225 & 0.0399 & 0.0839 & 0.0293 \\
 & ML-DMS & 0.0143 & 0.00204 & 0.00877 & 0.0083 \\
\midrule
$T=100$\,K, $M=3$ & VHS & 0.00281 & 0.00122 & 0.00654 & 0.0173 \\
 & ML-DMS & 0.00586 & \text{0.00346} & \text{0.0128} & 0.0103 \\
\midrule
$T=196$\,K, $M=1.71$ & VHS & 0.00377 & 0.00268 & 0.0077 & 0.0177 \\
 & ML-DMS & \text{0.0315} & \text{0.00965} & \text{0.042} & \text{0.0783} \\
\midrule
$T=196$\,K, $M=12.9$ & VHS & 0.0215 & 0.0392 & 0.0811 & 0.0298 \\
 & ML-DMS & 0.0155 & 0.00201 & 0.0113 & 0.0102 \\
\midrule
$T=196$\,K, $M=7$ & VHS & 0.0134 & 0.0228 & 0.0484 & 0.0165 \\
 & ML-DMS & \text{0.0255} & 0.00143 & 0.0103 & 0.0118 \\
\midrule
$T=28.3$\,K, $M=1.71$ & VHS & 0.016 & 0.0133 & 0.0229 & 0.0289 \\
 & ML-DMS & \text{0.0262} & 0.0073 & \text{0.0264} & \text{0.0456} \\
\midrule
$T=28.3$\,K, $M=12.9$ & VHS & 0.00891 & 0.0149 & 0.037 & 0.0154 \\
 & ML-DMS & 0.0086 & 0.00267 & 0.01 & 0.00774 \\
\midrule
$T=28.3$\,K, $M=7$ & VHS & 0.00617 & 0.00112 & 0.00944 & 0.0271 \\
 & ML-DMS & \text{0.0219} & \text{0.00149} & \text{0.00989} & 0.0126 \\
\midrule
$T=300$\,K, $M=7$ & VHS & 0.0128 & 0.0208 & 0.0442 & 0.0159 \\
 & ML-DMS & 0.00766 & 0.00219 & 0.00986 & 0.00822 \\
\midrule
$T=9.15$\,K, $M=1.71$ & VHS & 0.00969 & 0.00698 & 0.0176 & 0.0385 \\
 & ML-DMS & \text{0.023} & \text{0.00797} & \text{0.0258} & \text{0.0412} \\
\midrule
$T=9.15$\,K, $M=12.9$ & VHS & 0.00497 & 0.00116 & 0.0117 & 0.031 \\
 & ML-DMS & 0.0137 & 0.00395 & 0.0137 & 0.0124 \\
\midrule
$T=9.15$\,K, $M=7$ & VHS & 0.0101 & 0.00725 & 0.0204 & 0.0282 \\
 & ML-DMS & 0.00853 & 0.00178 & 0.00837 & 0.00788 \\
\bottomrule
\end{tabular}
}
\caption{Mean absolute error relative to CTC-DMS, normalised by the CTC-DMS jump across the shock. ML-DMS results are the worst-case across four independent simulations. }
\label{tab:shock_mae}
\end{table}

\begin{figure}
    \centering
        \includegraphics[height=0.425\textheight]{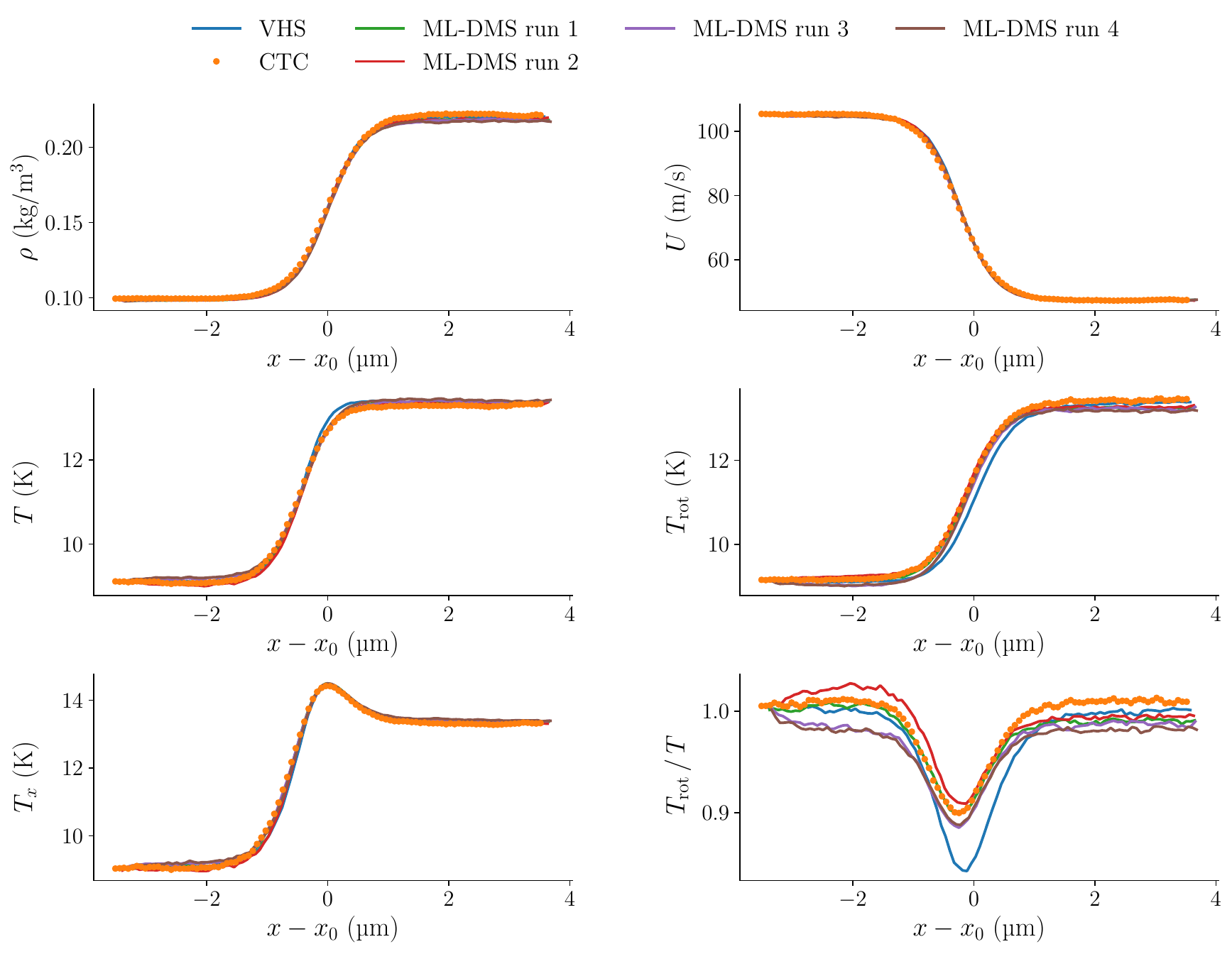}
    \caption{Shock profiles at $T_L=\qty{9.15}{\kelvin}$, Mach 1.71.}
    \label{fig:shock_T9.15_M1.71}
\end{figure}

\begin{figure}
    \centering
        \includegraphics[height=0.45\textheight]{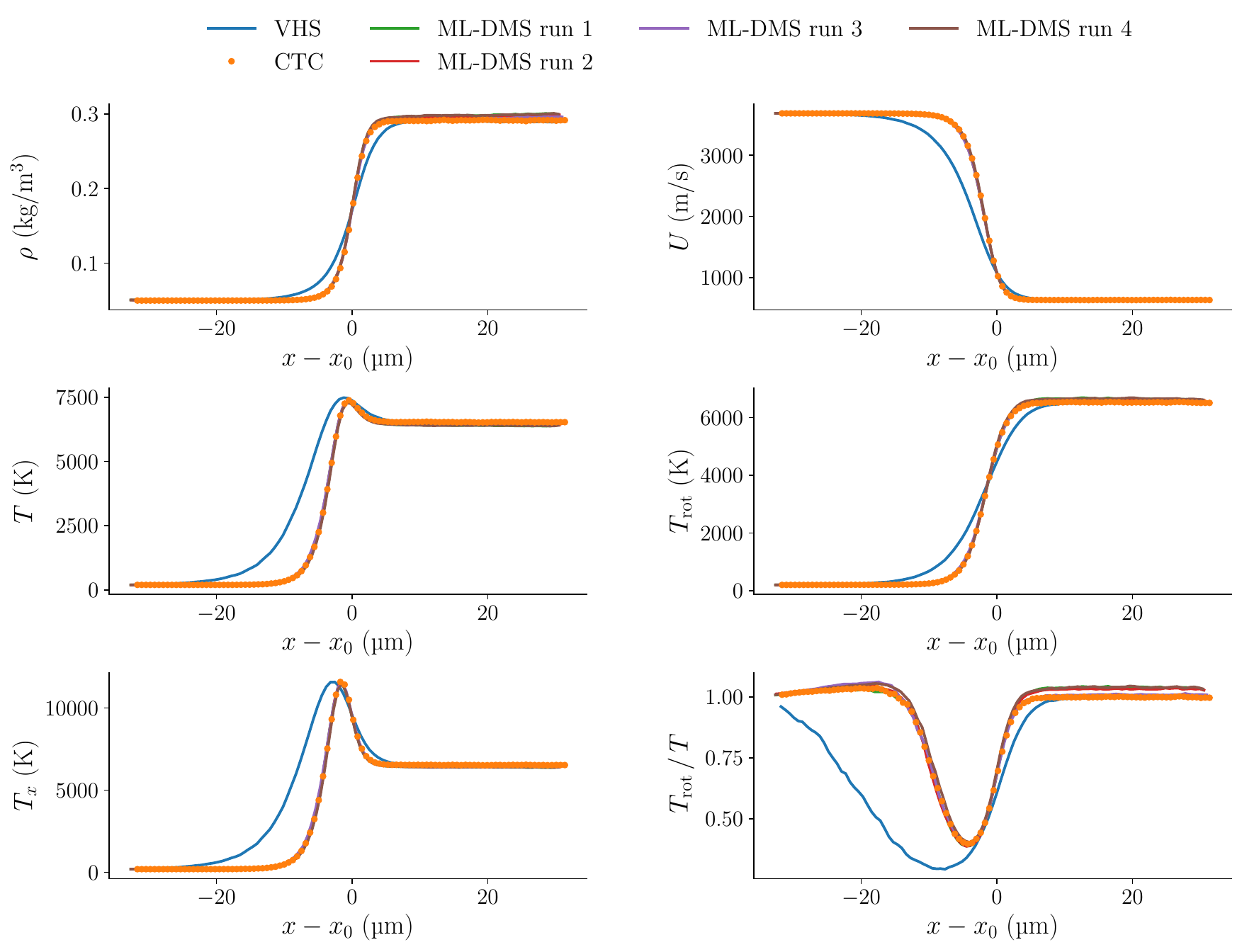}

    \caption{Shock profiles at $T_L=\qty{196}{\kelvin}$, Mach 12.9.}
    \label{fig:shock_T196_M12.9}
\end{figure}

\begin{figure}
    \centering
        \includegraphics[height=0.45\textheight]{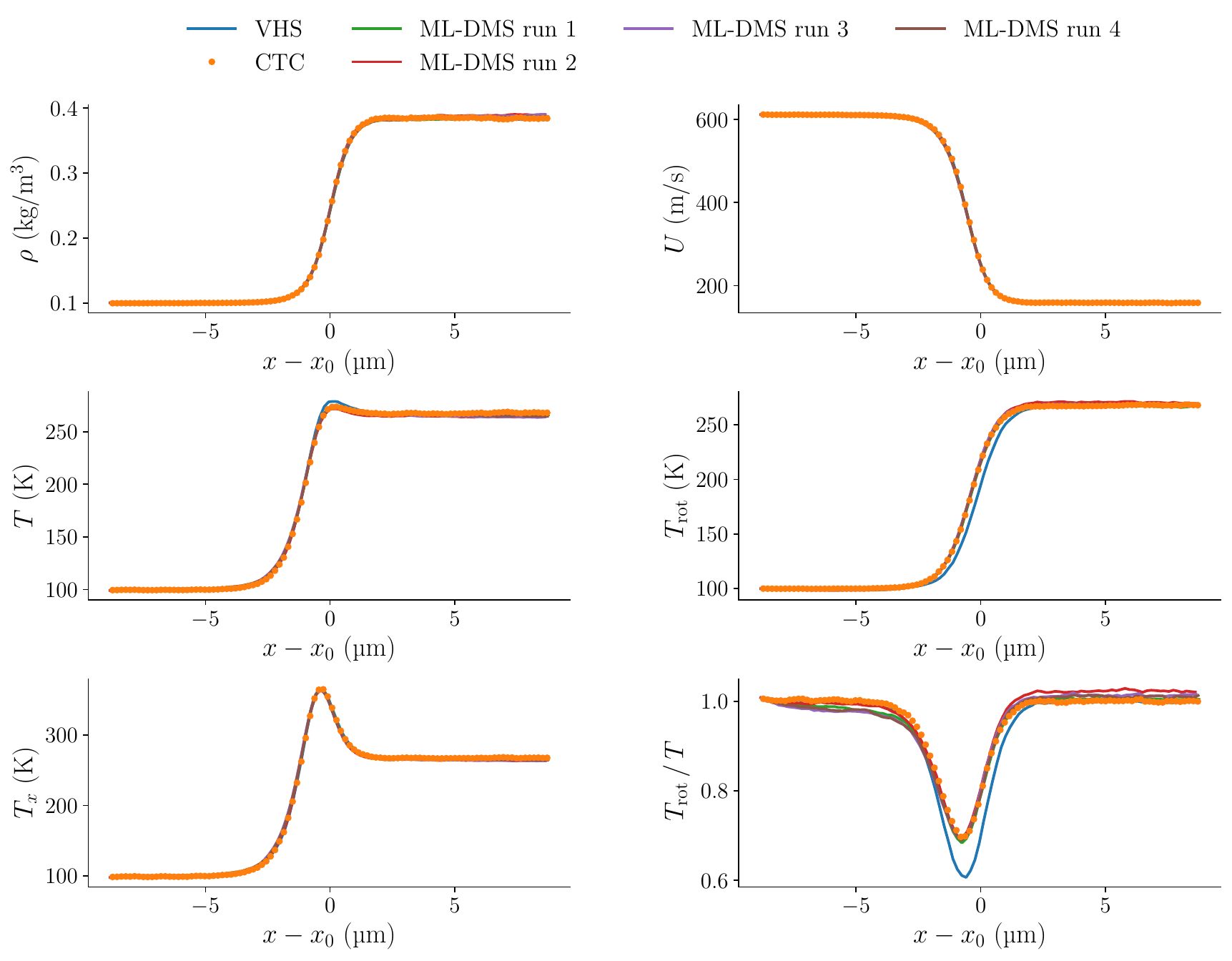}
        \caption{Representative prediction at conditions for which online ML-DMS hyperparameters were not tuned: shock profiles at $T_L=\qty{100}{\kelvin}$, Mach 3.
        }
    \label{fig:shock_out_of_sample_T100_M3.pdf}
\end{figure}

\Cref{fig:shock_T9.15_M1.71,fig:shock_T28.3_M7,fig:shock_T196_M12.9} show shock profiles for selected flow conditions in \Cref{table:sim_params}; \Cref{fig:shock_out_of_sample_T100_M3.pdf} shows an additional flow condition not used for ML-DMS hyperparameter selection. 
Across these conditions, ML-DMS closely reproduces the CTC-DMS profiles in the shock interior, where the flow is expected to be particularly sensitive to the details of molecular collisions. Small discrepancies between ML-DMS and CTC-DMS are apparent in the temperature ratio ${T}/{T_\mathrm{rot}}$, though these are small in comparison to the error incurred by VHS-DSMC.

The principal discrepancies occur in the downstream equilibrium temperatures. For example, \Cref{fig:shock_T9.15_M1.71} shows small differences between the downstream translational and rotational temperatures, where the two should agree at equilibrium. These discrepancies indicate that the model does not exactly recover the correct equilibrium distribution, although we note that large discrepancies occur only for a small number of the test conditions. This is consistent with a small violation of the principle of detailed balance for the models, which is not enforced by the model architecture.
Methods of enforcing detailed balance on our models will be the subject of future research. In particular, we previously developed a synthetic training data approach similar to that used in \cite{schütte2026conditionalnormalizingflowgassurface}, but this was found not to improve the accuracy of model predictions. Further work is required to determine how best to incorporate detailed balance into the learned collision distribution.

\begin{figure}
    \centering
    \begin{subfigure}{\linewidth}
    \centering
        \includegraphics[width=0.7\linewidth]{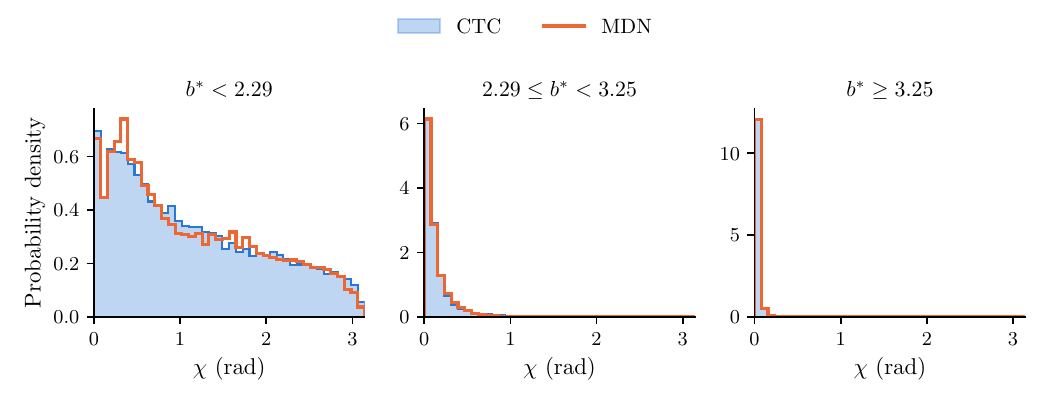}
        \caption{$T_L=\qty{28.3}{\kelvin}$, Mach 1.71}
    \end{subfigure}
    \begin{subfigure}{\linewidth}
    \centering
        \includegraphics[width=0.7\linewidth]{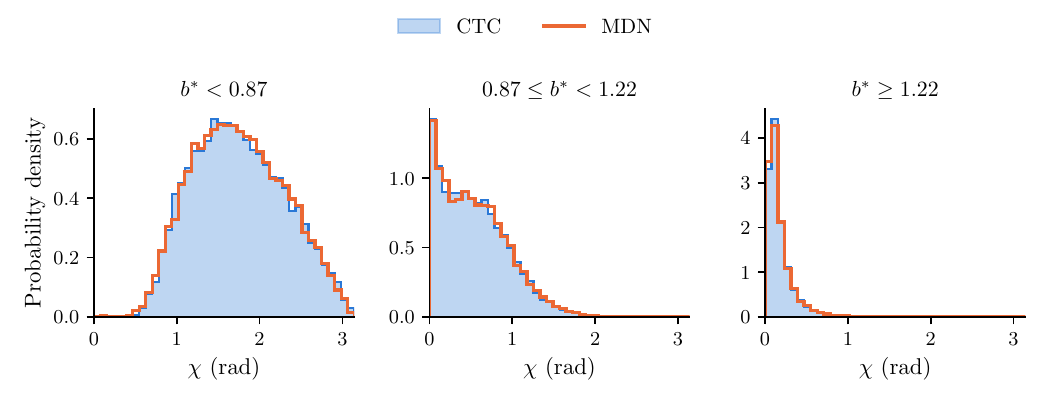}
        \caption{$T_L=\qty{28.3}{\kelvin}$, Mach 12.9}
    \end{subfigure}
    \caption{Marginal distribution of scattering angle $\chi$, conditional on $b^*$ terciles at low and high Mach number, after the final training step.}
    \label{fig:cond_marginal_chi}
\end{figure}

\subsection{Analysis of Model Output}

\Cref{fig:cond_marginal_chi} shows the marginal distribution of the scattering angle at the final training timestep at low and high Mach numbers for $T_L=\qty{28.3}{\kelvin}$. To give an indication of the conditional distribution, this is shown for three terciles in $b^*$. Both the ``true'' CTC training distribution and the result of sampling from the trained MDN at the same pre-collision states are shown. Across flow conditions and $b^*$ ranges, the optimised MDN closely reproduces the CTC scattering-angle distributions, indicating that the demonstrated accuracy of online ML-DMS is achieved due to the underlying physical correctness of the MDN.

\begin{figure} 
    \centering
    \begin{subfigure}{0.49\linewidth}
        \includegraphics[width=\linewidth]{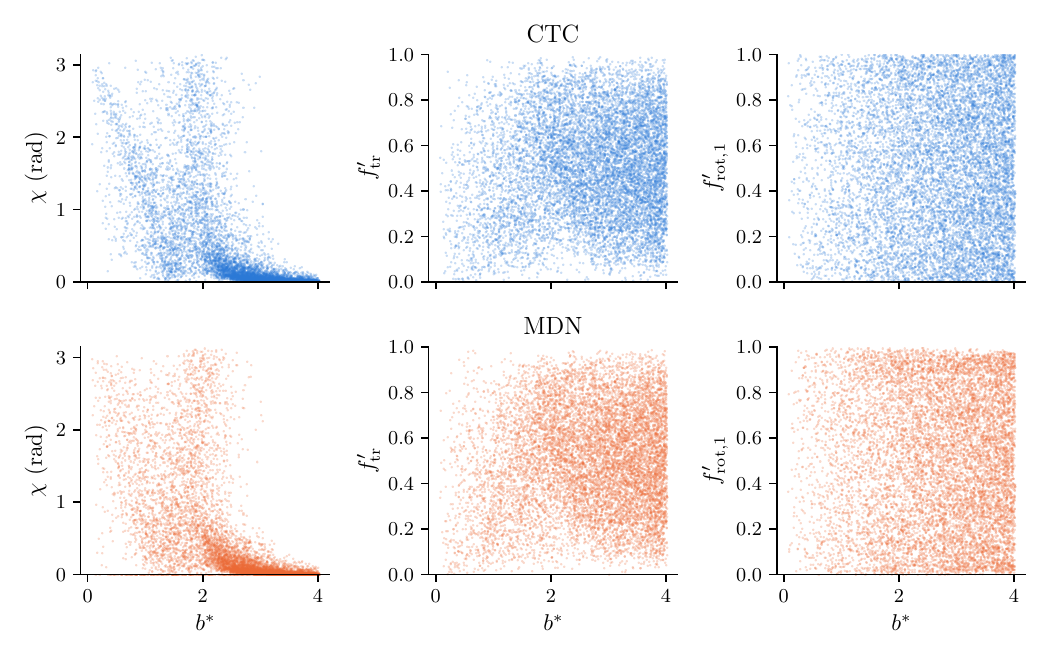}
        \caption{$T_L=\qty{28.3}{\kelvin}$, Mach 1.71}
    \end{subfigure}
    \begin{subfigure}{0.49\linewidth}
        \includegraphics[width=\linewidth]{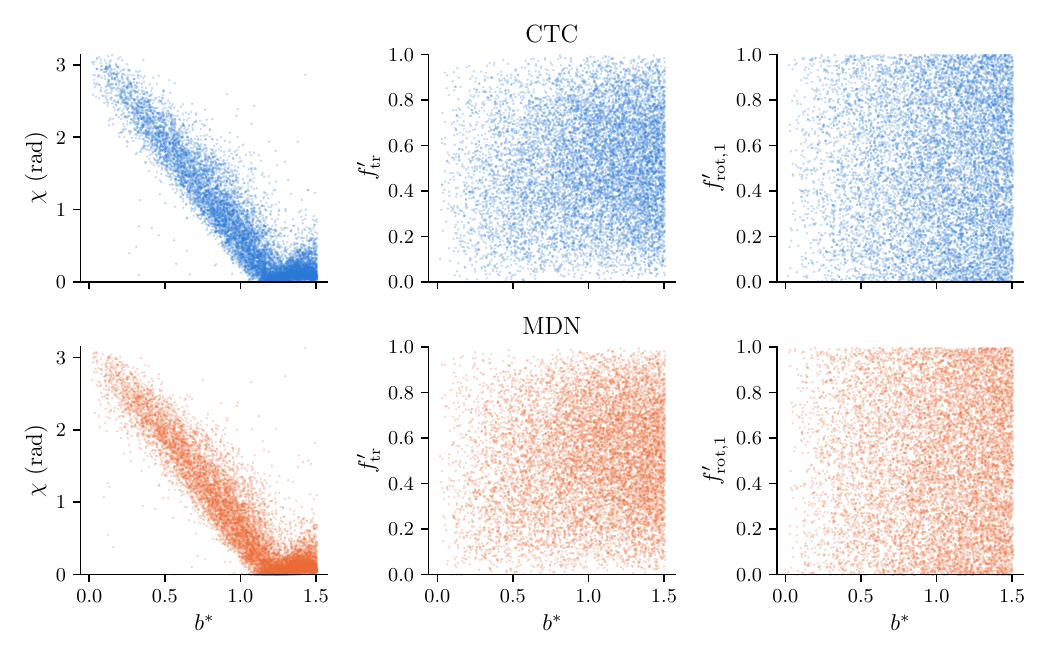}
        \caption{$T_L=\qty{28.3}{\kelvin}$, Mach 12.9}
    \end{subfigure}
    \caption{Scatter plots of model outputs vs $b^*$ at low and high Mach number, after the final training step.}
    \label{fig:scatter_b_star}
\end{figure}

\begin{figure} 
    \centering
    \begin{subfigure}{0.49\linewidth}
        \includegraphics[width=\linewidth]{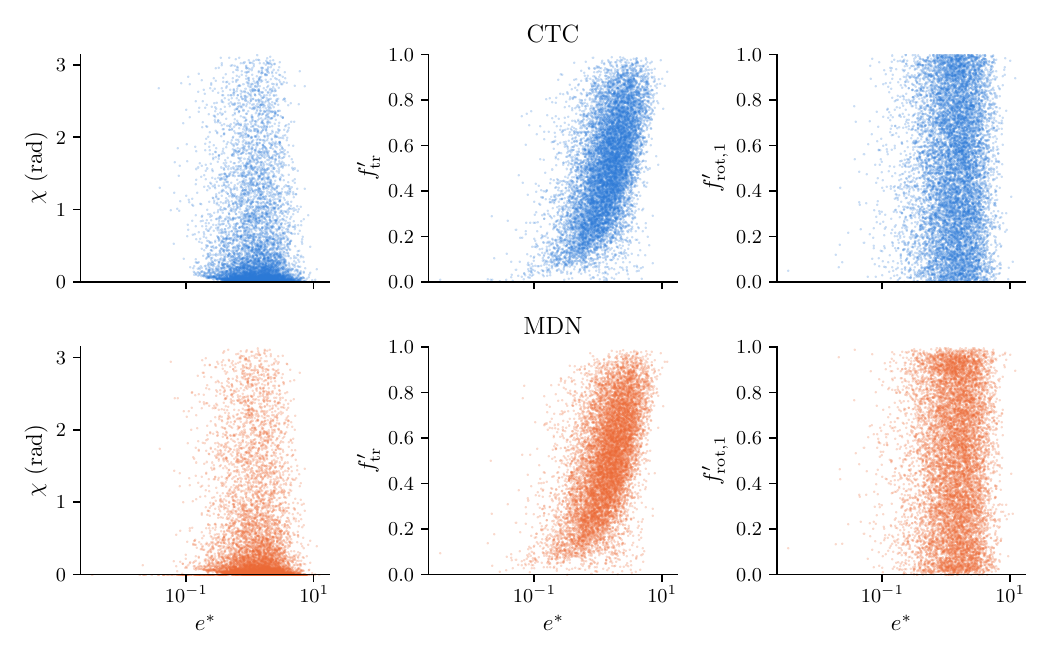}
        \caption{$T_L=\qty{28.3}{\kelvin}$, Mach 1.71}
    \end{subfigure}
    \begin{subfigure}{0.49\linewidth}
        \includegraphics[width=\linewidth]{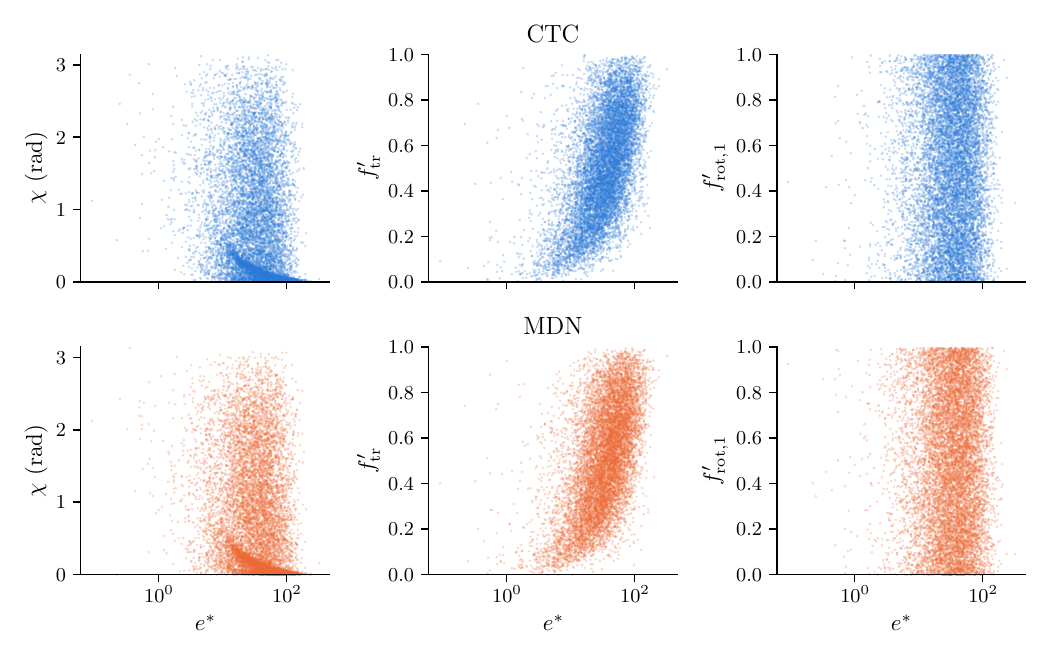}
        \caption{$T_L=\qty{28.3}{\kelvin}$, Mach 12.9}
    \end{subfigure}
    \caption{Scatter plots of model outputs against $\log e^*$ at low and high Mach number, after the final training step. Note the shift in the $x$-axis to significantly higher collision energies and different output distribution at higher Mach number, especially in the scattering angle $\chi$.}
    \label{fig:scatter_log_estar}
\end{figure}

\Cref{fig:scatter_b_star,fig:scatter_log_estar} show scatter plots of the model outputs from the CTC procedure and MDN sampling for Mach numbers 1.71 and 12.9. In \Cref{fig:scatter_b_star} these are plotted against the impact parameter $b^*$, showing the strong dependence of the scattering angle $\chi$ on $b^*$, and the relatively weaker dependences of the other two outputs. Once again the distributions vary strongly with Mach number and would be difficult to capture with an offline training dataset. \Cref{fig:scatter_log_estar} shows the same output variables against the pre-collision kinetic energy $e^*$ on a log scale. Noting the shift in the x-axis between the two plots, with the samples at Mach 12.9 taken at significantly higher collision energies, we see both the shape and location of the scattering angle distribution varying significantly between the two cases, while the energy redistribution ($R$ and $r$) shows a weaker dependence. 

\section{2D Flows}
\label{sec:2d}
We now apply the ML-DMS method to two-dimensional supersonic flows of nitrogen over a flat plate aligned with the free-stream. We consider free-stream Mach numbers $M\in\{3, 5\}$, density $\rho_L=\qty{0.1}{\kilogram\per\cubic\metre}$, temperature $T_L=\qty{28.3}{\kelvin}$ and Knudsen numbers $\text{Kn}\in\{0.1, 0.2\}$. We carry over the training algorithm and ML-DMS hyperparameters from the 1D cases; therefore, all of the 2D results can be considered test cases.

The domain size is $L_x = \lambda_L\text{Kn}^{-1}$ and $L_y = 0.5L_x$, where
the free-stream mean free path is $\lambda_L = (T_L/T_\text{ref})^{\omega-1/2}/(\sqrt{2}\pi n_L d_\text{ref}^2) = \qty{2.18e-7}{\metre}$. The Knudsen number is thus referenced to the domain length; the plate itself occupies the downstream $0.7L_x$, giving a plate-based Knudsen number of $\text{Kn}/0.7$. Particles enter the domain at the $x=0$ and $y=L_y$ boundaries, drawn from the one-sided Maxwellian with the free-stream density, mean velocity and temperature. The $y=0$ boundary transitions from specular reflection to a fully diffuse wall held at $T_w=\qty{300}{\kelvin}$ at $x=0.3L_x$, corresponding to the leading edge of the flat plate. The $x=L_x$ boundary is modelled as a vacuum outflow.

The grid is refined in proportion to $\text{Kn}^{-1}$ so that $\Delta x/\lambda_L=0.167$ in every case, and the particle count is scaled with the cell count to hold approximately 83 particles per cell. Consequently, the timestep depends only on the Mach number and gives a free-stream CFL number of 0.39 throughout. Grid sizes, particle counts, and time step sizes for each case are listed in \Cref{table:sim_params_flat_plate}, and VHS predictions use the same model parameters as before. The present 2D DSMC implementation was verified against the open-source SPARTA solver \cite{Plimpton}.

\begin{table}
\centering
\begin{tabular}{ cccccc }
 \toprule
 Mach & Kn & $N_x\times N_y$ & $N_p$ & $\Delta t$ (s) & Substeps  \\
 \midrule
 3 & 0.1 & $60\times40$ & \num{200000} & \qty{4.4e-11}{} & 15\\
 3 & 0.2 & $30\times20$ & \num{50000}  & \qty{4.4e-11}{} & 15 \\
 5 & 0.1 & $60\times40$ & \num{200000} & \qty{2.6e-11}{} & 15 \\
 5 & 0.2 & $30\times20$ & \num{50000}  & \qty{2.6e-11}{} & 15 \\
 \bottomrule
\end{tabular}
\caption{Complete list of 2D flat plate test cases presented in this paper along with simulation parameters. All cases share the free-stream density $\rho_L=\qty{0.1}{\kilogram\per\cubic\metre}$, temperature $T_L=\qty{28.3}{\kelvin}$ and diffuse wall temperature $T_w=\qty{300}{\kelvin}$. All cases are evaluated on the same hyperparameters tuned for the in-sample 1D cases, and therefore can be considered as test cases.} \label{table:sim_params_flat_plate}
\end{table}

VHS simulations are initialised from the free-stream Maxwellian, with the total particle count free to increase as the domain fills. ML-DMS and CTC-DMS simulations are restarted from the corresponding converged VHS simulation and so require a shorter transient: the free-stream-initialised VHS solution  converges within $13.3t_f$, with $t_f = L_x/u_\infty$, while a transient of only $4t_f$ is needed for the restarted ML-DMS and CTC-DMS runs. All runs are averaged over a further $13.3t_f$.
The ML-DMS method, including the cost of online training, is generally $1.4$--$3.5\times$ faster than CTC-DMS for these 2D cases.

\Cref{tab:flat_plate_mae} reports the mean absolute error of the VHS and ML-DMS solutions relative to CTC-DMS, normalised by the range of each flow variable across the domain from the CTC-DMS solution. For the four cases considered, the normalised ML-DMS errors in density, velocity, translational temperature and rotational temperature are all below 2.1\%.

\Cref{fig:flat_plate_M5_Kn_0.1_overlay} displays isocontours of density, streamwise velocity, translational temperature, and rotational temperature for a representative condition at Mach 5, $\text{Kn}=0.1$. The ML-DMS method closely reproduces the CTC-DMS for all flow variables, including the spatial structure of the flow near the leading edge and the regions of translational and rotational nonequilibrium. 
\Cref{fig:flat_plate_M5_Kn_0.1_error} shows the corresponding pointwise errors, which are small across the whole domain for ML-DMS, while VHS generally produces higher discrepancies. \Cref{fig:flat_plate_M5_Kn_0.1_error}  also displays alternative flow surrogates, discussed in \Cref{sec:deeponet}, which give large errors when evaluated out of sample.

\begin{table}
\centering
\begin{tabular}{llrrrr}
\toprule
Condition & Method & $\rho$ & $U$ & $T_\mathrm{tr}$ & $T_\mathrm{rot}$ \\
\midrule
$M=3$, $\mathrm{Kn}=0.1$ & VHS & 0.0177 & 0.0202 & 0.0169 & 0.0265 \\
 & ML-DMS & 0.00857 & 0.0105 & 0.00925 & 0.0108 \\
\midrule
$M=3$, $\mathrm{Kn}=0.2$ & VHS & 0.0148 & 0.0175 & 0.0119 & 0.0286 \\
 & ML-DMS & 0.0103 & 0.0114 & 0.00644 & 0.0205 \\
\midrule
$M=5$, $\mathrm{Kn}=0.1$ & VHS & 0.0103 & 0.0102 & 0.0207 & 0.0358 \\
 & ML-DMS & 0.00805 & 0.00598 & 0.00691 & 0.01 \\
\midrule
$M=5$, $\mathrm{Kn}=0.2$ & VHS & 0.0136 & 0.0109 & 0.0173 & 0.0331 \\
 & ML-DMS & 0.0151 & 0.0149 & 0.0175 & 0.0156 \\
\bottomrule
\end{tabular}
\caption{Mean absolute error of each collision model relative to CTC, per flat-plate condition, normalised by the CTC field range across the domain (dimensionless).}
\label{tab:flat_plate_mae}
\end{table}

\newcommand{\flatplatefigures}[2]{

\begin{figure}
    \centering
    \includegraphics[width=\linewidth]{flat_plate/overlay_T28.3_Ma#1_Kn#2_s567.pdf}
    \caption{Overlaid level sets of $\rho$, $U$, $T$ and $T_\mathrm{rot}$ for the
    flow over a flat plate at $M=#1$, $\mathrm{Kn}=#2$: CTC-DMS (solid black),
    VHS (dashed blue) and ML-DMS (dotted orange). }
    \label{fig:flat_plate_M#1_Kn_#2_overlay}
\end{figure}

\begin{figure}
    \centering
    \includegraphics[width=\linewidth]{deeponet/2d/holdout_Ma#1_Kn#2/error_maps_T28.3_Ma#1_Kn#2_s567.pdf}
    \caption{Pointwise error relative to CTC-DMS for the flow over a flat plate at
    $M=#1$, $\mathrm{Kn}=#2$. The top row shows the CTC-DMS field; the next rows show the absolute error of VHS and ML-DMS as well as DeepONet and FNO (evaluated at the held-out condition).
    The inset gives the mean absolute error as a percentage of the
    CTC-DMS field range.}
    \label{fig:flat_plate_M#1_Kn_#2_error}
\end{figure}

}

\flatplatefigures{5}{0.1}

\section{Comparison with Other Scientific Machine Learning Methods}
\label{sec:deeponet}
We also compare ML-DMS with direct surrogates of the flow solution, which aim to predict flow profiles directly from the free-stream conditions. We consider two neural-operator architectures: the deep operator network (DeepONet) \cite{deeponet} and the Fourier neural operator (FNO) \cite{fno}. Both learn a map from the free-stream conditions to the flow solution, but represent this map differently. The DeepONet uses separate branch and trunk networks to encode the free-stream conditions and spatial coordinates, respectively. Its output is the inner product of the branch-network outputs with a set of basis functions produced by the trunk network. The FNO instead operates on the solution grid as a whole, using Fourier-space convolutions to learn spatially dependent transformations of the input fields.

\subsection{Network Architectures and Inputs}

In each of the 1D and 2D cases, the DeepONet and FNO have approximately the same number of trainable parameters and use the same training data and loss functions, allowing direct performance comparisons.

For the 1D shock problem, the inputs to both networks are the free-stream density, temperature and Mach number, together with the shock-centred position $(x-x_0)/\lambda$. The DeepONet takes the free-stream conditions as branch inputs and the spatial coordinate as the trunk input. Both networks comprise three hidden layers of 64 neurons with $\tanh$ activation, and the trunk network provides 32 basis functions, giving $\num{2.7e4}$ trainable parameters.

The 1D shock FNO operates on the complete 100-point profile for each set of free-stream conditions. The free-stream conditions are appended to the spatial coordinates as constant input channels at every grid point and lifted pointwise into a wider channel space. This representation is passed through four Fourier layers of width 16, each comprising a pointwise linear map and a convolution in Fourier space, retaining the 12 lowest modes, followed by a GELU activation. A final pointwise two-layer network projects the resulting representation onto the output fields. Since the spatial domain is not periodic, the input is zero-padded by $20\%$ of its length before the Fourier layers and cropped afterwards. The FNO has $\num{2.8e4}$ trainable parameters.

For the 2D flat-plate problem, the inputs are the free-stream Mach and Knudsen numbers, $(M,\log_{10}\mathrm{Kn})$, together with the domain-normalised spatial coordinates $(x/L_x,y/L_x)$. The four output fields are
$\rho/\rho_\infty$, $U/U_\infty$, $T_\mathrm{tr}/T_\infty$ and $T_\mathrm{rot}/T_\infty$. Density and both temperature fields are learned in logarithmic space.
The DeepONet takes $(M,\log_{10}\mathrm{Kn})$ as branch inputs and the spatial coordinates as trunk inputs. Both networks are four-layer multilayer perceptrons with 128 neurons per layer and $\tanh$ activation. The trunk network provides 64 basis functions, shared between the four output fields, giving $\num{1.4e5}$ trainable parameters.

The 2D flat-plate FNO uses four Fourier layers of width 14, retaining the 8 lowest modes in the $x$ direction and 6 in the $y$ direction, giving $\num{1.5e5}$ trainable parameters. As in the 1D case, the free-stream conditions are appended as constant input channels, and the network comprises an initial pointwise lifting, a sequence of Fourier layers and a final pointwise projection. The network is evaluated on the native grid for each flow condition ($60\times40$ cells at $\mathrm{Kn}=0.1$ and $30\times20$ at $\mathrm{Kn}=0.2$). Since the Fourier modes are defined relative to the domain rather than the grid resolution, the same network weights can be used at both resolutions.

\subsection{Training Procedure}

For the 1D shock, both networks are trained on the in-sample conditions listed in \Cref{table:sim_params}. The 1D shock training objective is the mean squared error in the normalised shock profiles, summed over all training conditions. Both networks are trained for 4000 epochs using the ADAM \cite{adam} optimiser with a learning rate of $\num{2e-3}$.

For the 2D flat-plate problem, the networks are trained directly on CTC-DMS flow fields at three conditions: $M=3$ with $\mathrm{Kn}=0.1$ and $0.2$, and $M=5$ with $\mathrm{Kn}=0.2$, with $T_\infty=\SI{28.3}{\kelvin}$ and $T_w=\SI{300}{\kelvin}$. The held-out condition is $M=5$, $\mathrm{Kn}=0.1$.
The flat-plate training objective is the mean squared error in standardised output space, averaged over the spatial grid, output fields and training conditions. In particular, each training condition is weighted equally, irrespective of its grid resolution. 
Both networks are trained using full-batch ADAM with an initial learning rate of $\num{2e-3}$ and cosine decay. Training is stopped when the range-normalised mean absolute error of every output field at every training condition, measured against the CTC-DMS reference solution, is at most $1\%$. This threshold gives an in-sample accuracy comparable to that of ML-DMS. It is reached after 2000 epochs for the DeepONet and 500 epochs for the FNO.

\subsection{Results and Discussion}

\begin{figure}
    \centering
    \begin{subfigure}[t]{0.48\linewidth}
        \centering
        \includegraphics[width=\linewidth]{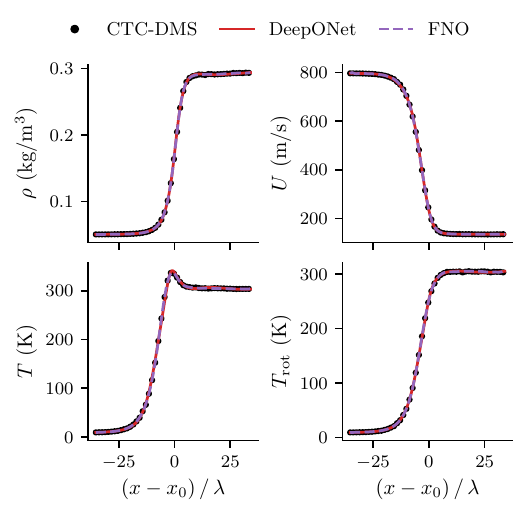}
        \caption{In-sample. Mach 12.9, $T_L=\qty{9.15}{\kelvin}$.}
    \end{subfigure}%
    \hfill
    \begin{subfigure}[t]{0.48\linewidth}
        \centering
        \includegraphics[width=\linewidth]{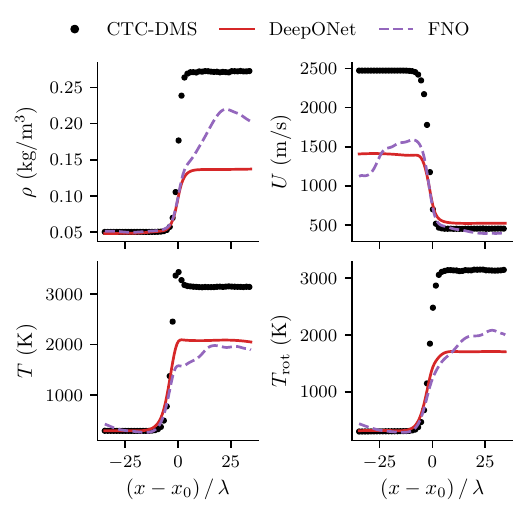}
        \caption{Out-of-sample. Mach 7, $T_L=\qty{300}{\kelvin}$.}
    \end{subfigure}
    \caption{Representative in-sample and out-of-sample shock profiles
    for the direct flow surrogate models.}
    \label{fig:1d_surrogates}
\end{figure}

As shown in \Cref{fig:1d_surrogates}, both architectures achieve good in-sample accuracy for 1D shocks. However, when evaluated on out-of-sample flow conditions, their accuracy deteriorates substantially, both for the 1D problem (\Cref{fig:1d_surrogates}) and the 2D flat-plate problem (\Cref{fig:flat_plate_M5_Kn_0.1_error}). In particular, neither architecture reproduces the held-out CTC-DMS solutions with accuracy comparable to ML-DMS.

These results illustrate a limitation of direct flow surrogate models when only a small number of high-fidelity training solutions are available. Although both operator networks reproduce the training conditions accurately, they do not reliably predict the held-out conditions considered here, and the choice of architecture does not substantially change this conclusion. By contrast, ML-DMS retains the particle simulation and learns only the local collision dynamics, using CTC data generated at each new flow condition. The two approaches therefore have different requirements for training data and generalisation: direct flow surrogates must learn to predict complete flow solutions across the parameter space, whereas ML-DMS learns the underlying collision dynamics in situ, at the cost of additional online training. When only limited high-fidelity flow data are available, the latter approach offers substantially better accuracy for the cases considered here.

\section{Computational Efficiency}
\label{sec:comp_cost}
All trajectory calculations are carried out on an NVIDIA H100 GPU using a custom CUDA kernel. 
Significant computational speedup ($\sim 2$--$10\times$ in the 1D cases, and $1.4$--$3.5\times$ in the 2D cases) is observed when comparing CTC-DMS to ML-DMS with the neural network collision model. These speedups include the amortised cost of online training; Table~\ref{table:comp_cost} reports average wall times per timestep at each test condition. Trained models are able to accurately predict the results of CTC-DMS at significantly lower cost, with inference steps substantially cheaper than CTC steps. However, the online training necessary to achieve this accuracy remains a large overhead. Methods of further reducing this overhead cost by initialising the model from a pre-trained network are a subject of future research. 

The largest speedups generally occur at lower Mach numbers and temperatures, where a larger maximum impact parameter is required to account for the influence of slow-moving, long-lived collisions. These simulations require a larger number of trajectory calculations to be carried out, and therefore have a greater potential for acceleration.

\begin{table}
\centering\begin{tabular}{ cccccc }
 \toprule
  Test Case & CTC (s) & ML-DMS Average (s) & Training (s) & Inference (s) & Speedup\\
 \midrule
 \qty{9.15}{\kelvin}, Mach 1.71 & 10.9 & 1.20 & 200 & 0.532 & {\boldmath$9.2\times$} \\
 \qty{9.15}{\kelvin}, Mach 7 & 7.28 & 2.10 & 234 & 0.546 & {\boldmath$3.5\times$} \\
 \qty{9.15}{\kelvin}, Mach 12.9 & 10.9 & 2.38 & 236 & 0.806 & {\boldmath$4.6\times$} \\
 \qty{28.3}{\kelvin}, Mach 1.71 & 7.30 & 1.24 & 208 & 0.543 & {\boldmath$5.9\times$} \\
 \qty{28.3}{\kelvin}, Mach 7 & 11.3 & 2.46 & 250 & 0.799 & {\boldmath$4.6\times$} \\
 \qty{28.3}{\kelvin}, Mach 12.9 & 8.84 & 2.19 & 209 & 0.803 & {\boldmath$4.0\times$} \\
 \qty{100}{\kelvin}, Mach 3 & 12.2 & 2.72 & 244 & 1.10 & {\boldmath$4.5\times$} \\
 \qty{100}{\kelvin}, Mach 15 & 8.34 & 2.62 & 234 & 1.06 & {\boldmath$3.2\times$} \\
 \qty{196}{\kelvin}, Mach 1.71 & 12.3 & 1.94 & 247 & 1.08 & {\boldmath$6.3\times$} \\
 \qty{196}{\kelvin}, Mach 7 & 7.44 & 2.63 & 235 & 1.07 & {\boldmath$2.8\times$} \\
 \qty{196}{\kelvin}, Mach 12.9 & 6.27 & 2.65 & 239 & 1.07 & {\boldmath$2.4\times$} \\
 \qty{300}{\kelvin}, Mach 7 & 5.16 & 2.59 & 227 & 1.09 & {\boldmath$2.0\times$} \\
  \midrule
  \qty{28.3}{\kelvin}, Mach 3, Kn 0.1 & 19.2 & 11.7 & 40.1 & 11.6 & {\boldmath$1.6\times$} \\
 \qty{28.3}{\kelvin}, Mach 3, Kn 0.2 & 10.6 & 3.07 & 22.4 & 2.92 & {\boldmath$3.5\times$} \\
 \qty{28.3}{\kelvin}, Mach 5, Kn 0.1 & 15.8 & 11.6 & 29.7 & 11.5 & {\boldmath$1.4\times$} \\
 \qty{28.3}{\kelvin}, Mach 5, Kn 0.2 & 7.25 & 2.91 & 15.6 & 2.83 & {\boldmath$2.5\times$} \\
 \bottomrule
 
\end{tabular}

\caption{Comparison of average wall time for one DSMC timestep at each simulation condition, both 1D and 2D. The training column gives the average walltime per timestep spent generating CTC data and updating the MDN during the initial training phase. The inference column gives the average wall time per subsequent simulation timestep. For online simulations, average values are representative for the whole length of the simulation, across both training and inference timesteps. } \label{table:comp_cost}
\end{table}

\section{Conclusion}

We develop a machine learning method to accelerate DMS by replacing costly molecular trajectory calculations with a neural network model of collision outcomes. Rather than attempting to learn the full deterministic dynamics of collisions between diatomic molecules, we learn the conditional distribution of the scattering angle and the redistribution of energy between translational and rotational modes. We represent this distribution using a mixture density network (MDN), which parametrises a mixture of multivariate Gaussian distributions with weights, means and covariances dependent on the pre-collision state. Collision outcomes are then sampled from this distribution, while conserving momentum and energy exactly by construction. 

The model is trained online using CTC data generated in situ during an initial phase of each simulation. Since generating training data is itself computationally expensive, this approach concentrates the available CTC evaluations on the collision states encountered by the flow, rather than requiring a large offline dataset covering a broad range of possible conditions. We also compare against an offline-trained collision model and direct flow-level surrogates using DeepONet and Fourier neural operators. The offline collision model and direct flow surrogates reproduce CTC-DMS at some conditions but exhibit substantial discrepancies at others, whereas online ML-DMS gives consistently good agreement across the conditions considered. We have demonstrated that the ML-DMS method can closely reproduce CTC-DMS simulations of one-dimensional shocks and two-dimensional supersonic flows over a flat plate, using a single set of training hyperparameters across a wide range of conditions. The method achieves end-to-end computational acceleration of approximately $2$--$10\times$ for the one-dimensional cases and $1.4$--$3.5\times$ for the two-dimensional cases, including the cost of online training.

While the present models closely reproduce CTC-DMS predictions, some discrepancies remain in the downstream equilibrium regions of the shock profiles. Further improvements may be possible by constraining the learned collision distributions to satisfy detailed balance, which is not enforced by the present model. The computational cost of online training also remains a significant overhead, which could potentially be reduced through pre-training or warm-starting the models. Future work will focus on extending the methodology to flows with active vibrational degrees of freedom and chemical reactions such as dissociation, as a further step towards efficient molecularly informed simulation of non-equilibrium flows in air.

\section*{Acknowledgements}
This publication is based on work supported by the EPSRC Centre for Doctoral Training in Mathematics of Random Systems: Analysis, Modelling and Simulation (EP/S023925/1), and by the U.S.\ Department of Defense, Office of Naval Research, under Award N00014-22-1-2441. Computational work was carried out using resources of the Oxford Advanced Research Computing service. 

\section*{Data Availability}

The computer codes and datasets required to reproduce the findings of this paper will be made available at 10.5281/zenodo.24786283.

\printbibliography
\appendix

\clearpage

\end{document}